\documentclass[reprint,aps,prb,amsmath,amssymb,floats,superscriptaddress]{revtex4-2}
\usepackage {slashed}
\usepackage {orcidlink}

\makeatletter

\usepackage{amsmath, amssymb}
\usepackage{mathrsfs}
\usepackage{natbib}
\usepackage[normalem]{ulem}
\usepackage[utf8]{inputenc}
\usepackage[T1]{fontenc}
\usepackage{amsmath}
\usepackage{booktabs} 
\usepackage{braket}
\usepackage{bm}
\usepackage{dsfont}
\usepackage{adjustbox}
\usepackage{graphicx}
\usepackage{enumitem}
\usepackage{bbm}
\usepackage{tikz}
\usetikzlibrary{arrows.meta,decorations.markings,intersections}

\usetikzlibrary{decorations.markings,intersections}

\tikzset{
  thinarc/.style={draw, line width=0.4pt},
  arrowone/.style={
    postaction={decorate},
    decoration={markings,
      mark=at position 0.50 with {\arrow{Latex[length=2mm]}}
    }
  },
  arrowtwo/.style={
    postaction={decorate},
    decoration={markings,
      mark=at position 0.28 with {\arrow{Latex[length=2mm]}},
      mark=at position 0.72 with {\arrow{Latex[length=2mm]}}
    }
  },
  arrowthree/.style={
    postaction={decorate},
    decoration={markings,
      mark=at position 0.18 with {\arrow{Latex[length=2mm]}},
      mark=at position 0.50 with {\arrow{Latex[length=2mm]}},
      mark=at position 0.82 with {\arrow{Latex[length=2mm]}}
    }}}
\usepackage{physics}
\usepackage{microtype}

\newcommand{\bq}{{\bf q}}

\newcommand{\nn}{\nonumber}
\newcommand{\beq}{\begin{equation}}
\newcommand{\eeq}{\end{equation}}
\newcommand{\bea}{\begin{eqnarray}}
\newcommand{\eea}{\end{eqnarray}}
\newcommand{\bse}{\begin{subequations}}
\newcommand{\ese}{\end{subequations}}
\newcommand{\bwt}{\begin{widetext}}
\newcommand{\ewt}{\end{widetext}}

\newcommand\im{{\mathrm{Im}}}
\usepackage{color}
\usepackage{xcolor}
\usepackage{comment}

\newcommand{\br}{{\bf r}}

\begin{document}

\title{Magneto-Oscillations of Phonon Thermal Conductivity 
due to
Interaction with Landau-Quantized Electrons}
\author{Yueh-Chen Lee}
\affiliation{School of Physics and Astronomy, University of Minnesota, Minneapolis, Minnesota 55455, USA}
\author{Wen-Han Kao}
\affiliation{Department of Physics, University of Wisconsin-Madison, Madison, Wisconsin 53706, USA}
\author{Natalia B. Perkins}
\affiliation{School of Physics and Astronomy, University of Minnesota, Minneapolis, Minnesota 55455, USA}
\author{ Dmitrii L. Maslov}
\affiliation{Department of Physics and Institute for Fundamental Theory, University of Florida, Gainesville, Florida 32611, USA}

\begin{abstract}
Landau quantization produces pronounced quantum oscillations in the
electronic properties of metals. In thermal transport, its effects
extend beyond the electronic contribution: the Landau-level structure
strongly modulates phonon--electron scattering and can thereby produce
quantum oscillations in the phonon thermal conductivity. 
We develop a microscopic theory of 
quantum magneto-oscillations of the phonon thermal conductivity in a two-dimensional system arising from phonon scattering by electrons with a disorder-broadened Landau-level spectrum.
 The temperature dependence of the phonon thermal conductivity is governed by the interplay of the thermal phonon wavelength, the electronic cyclotron radius, and the diffusion length of electrons within a Landau level. 
At low temperatures, when the thermal phonon wavelength is longer than the cyclotron radius,
phonons probe diffusive
electronic dynamics.
In this regime,
the thermal conductivity
evolves from the boundary-limited $T^2$ behavior through an
intermediate logarithmic regime and, when phonon--electron scattering
saturates at a $T$-independent value,
back to a $T^2$ dependence. With increasing temperature,
the characteristic phonon wavelength becomes comparable to the
cyclotron radius, and phonons begin to resolve the electronic
cyclotron motion. The oscillatory Landau-level form factor then
strongly modulates phonon--electron scattering and eventually leads
to a 
nonanalytic behavior: $\kappa_{\rm ph}\propto T^{3/2}$.
In addition, the electronic and phonon contributions to the thermal
conductivity oscillate with opposite phases, so that increasing
temperature can drive a crossover from electron-dominated to
phonon-dominated thermal quantum oscillations. Using parameters
appropriate for Bernal bilayer graphene, we find that this crossover
can occur at experimentally accessible temperatures and magnetic
fields. 
\end{abstract}

\date{\today}

\maketitle

\section{Introduction}
Thermal transport provides a powerful probe of low-energy excitations
in conducting quantum materials, offering information complementary
to charge transport and thermodynamic measurements. Heat can be
carried by both electrons and lattice vibrations (phonons), with
their relative contributions depending sensitively on temperature,
disorder, and magnetic field. In a magnetic field, electronic states
are quantized into Landau levels, giving rise to quantum oscillations
in a wide range of transport and thermodynamic observables
\cite{Ziman1960,lifshitz1980,Shoenberg1984,AshcroftMermin,vagner2006, lifshits1958,Andreev1961,itskovsky2001,Solyom2008Volume2,Azbel1957,kosevich1957,lifshitz1955,lifshitz1956,LifshitzAzbel1956}.
Their manifestation in thermal conductivity is more subtle because
both electrons and phonons contribute to the heat current.

Conventionally, thermal quantum oscillations are associated with the
electronic contribution, while phonons are regarded as a smooth
background. If electrons are scattered elastically, which is the case, e.g., 
at sufficiently low temperatures, the electronic thermal
conductivity $\kappa_{\rm el}$ is often related to the electrical
conductivity $\sigma$ through the Wiedemann--Franz (WF) law,
\begin{equation}
    \frac{\kappa_{\rm el}}{\sigma}=L_0T,
    \qquad
    L_0=\frac{\pi^2}{3}\left(\frac{k_B}{e}\right)^2.
    \label{eq:WF}
\end{equation}
The WF law  holds both at zero magnetic
field and in the classically strong-field regime, where Eq.~\eqref{eq:WF} relates the corresponding
components of the electrical and thermal
conductivity tensors.
In a quantizing magnetic field, however, 
the relation between the oscillatory parts of $\sigma$ and $\kappa_{\rm el}$ follows Eq.~\eqref{eq:WF} only  in the
$T\to 0$ limit. At finite temperatures, deviations arise because the two quantities involve different thermal averages over the Landau-level spectrum,
even when scattering remains purely elastic.
This difference
can even lead to out-of-phase oscillations in $\sigma$ and $\kappa_{\rm el}$, see Appendix \ref{app:WF}.
Furthermore,
in multiband systems 
with compensated electron and hole pockets, such as in Bi,
a thermoelectric effect--
bipolar diffusion-- can
provide the 
main
contribution
to the electronic
thermal conductivity 
in strong magnetic fields. These effects must therefore
be considered when interpreting thermal quantum
oscillations, especially in compensated semimetals.

There is, however, another important mechanism
that is central to the present work. Landau
quantization affects not only electronic transport
but also the scattering of phonons by electrons.
As the electronic spectrum evolves with magnetic
field, the electronic states available for
phonon scattering change, leading to an oscillatory
phonon--electron scattering rate. This, in turn,
modulates the phonon mean free path and hence the
phonon thermal conductivity. When phonon--electron
scattering becomes stronger, phonons carry heat
less efficiently, so that an enhancement of the
electronic contribution can be accompanied by
a suppression of the phonon contribution.
Consequently, the two contributions can exhibit
quantum oscillations with opposite phases.

Evidence that phonons can contribute to thermal quantum oscillations
dates back to early experiments on bismuth. Steele and Babiskin
first observed oscillations in thermal conductivity that were
periodic in inverse magnetic field, with minima nearly coinciding
with those of electrical resistivity, contrary to the behavior
expected from a simple WF description of electronic
heat transport \cite{steele1955oscillatory}. They therefore
suggested that the lattice contribution itself depends on magnetic
field, possibly through phonon scattering by electrons.
Subsequent measurements by Bhagat and Manchon revealed
thermal-conductivity oscillations reaching $7$--$8\%$
of the zero-field value at $1.3$~K, when phonons
carry most of the heat \cite{Bhagat1967}.

Importantly, even allowing for deviations from the
WF law in a quantizing magnetic field,
estimates of the electronic thermal conductivity in
bismuth are far too small to account for the observed
oscillation amplitudes. This provides strong evidence
that the phonon contribution is essential to explaining
these oscillations. The proposed mechanism involves
the modulation of phonon--electron scattering and the
resulting phonon mean free path by Landau-quantized
electrons \cite{PRATT197874}. However, this
interpretation remained largely phenomenological,
without a microscopic theory connecting the
Landau-level structure to the phonon thermal conductivity.

Similar antiphase oscillations were later observed
in the phonon-dominated thermal conductance of
GaAs/AlGaAs two-dimensional electron gases
\cite{Eisenstein1987}. More recently, unusually
large thermal quantum oscillations and strong
deviations from the WF expectation
have been reported in several low-carrier-density
semimetals, including TaAs, NbP, and ZrTe$_5$
\cite{Xiang2019,Tanwar2022,Bermond2025}.
Particularly striking are the results for TaAs,
where the thermal-conductivity oscillations
exceed the conventional electronic
WF estimate by nearly two orders
of magnitude. Although deviations from the WF
law and thermoelectric effects associated with
the multiband, three-dimensional electronic
structure complicate the interpretation, the
large oscillation amplitudes suggest that
phonons may play an essential role in thermal
quantum oscillations in these materials as well. 

Previous theoretical studies have shown that Landau
quantization can produce pronounced oscillations in
acoustic-phonon absorption, velocity, and attenuation
\cite{Gurevich1961,Zhang2020}. However, how such
oscillatory phonon--electron scattering affects
phonon thermal conductivity, particularly its
temperature dependence across different dynamical
regimes, remains less well understood.

In this work, we develop a microscopic theory of the phonon
contribution to thermal transport in a two-dimensional electron system
with disorder-broadened Landau levels. 
Starting from the electronic
polarization function, we treat disorder microscopically, including both
the disorder broadening of the electronic Green's functions and the
associated impurity-ladder vertex corrections. This allows us to
derive the phonon--electron scattering rate across the different
dynamical regimes within a unified framework.

We show that the resulting behavior is controlled by the relation
between the characteristic wavelength of thermal phonons and the
electronic cyclotron radius. At low temperatures, long-wavelength
phonons probe the diffusive dynamics of the electron density within a
Landau level. As the temperature increases, the characteristic phonon
wavelength decreases and phonons begin to resolve the electronic
cyclotron motion, leading to a qualitatively different regime of
phonon transport. These regimes give rise to distinct temperature
dependences of the phonon thermal conductivity. We also find that the
electronic and phonon contributions to the thermal conductivity
naturally oscillate with opposite phases, allowing temperature {and field} to
drive a crossover from electron-dominated to phonon-dominated thermal
quantum oscillations. Applying the theory to Bernal bilayer graphene,
we show that this crossover can occur at experimentally accessible
temperatures and magnetic fields.

The remainder of the paper is organized as follows.
In Sec.~\ref{sec:microscopics}, we introduce the microscopic model and formulate the
phonon--electron scattering problem in a magnetic field.
In Sec.~\ref{Sec:strong-field}, we analyze the phonon--electron scattering rate in the
strong-field regime, distinguishing the diffusive and ballistic
regimes. In Sec.~\ref{thermal-general}, we use these results to determine the phonon
thermal conductivity and its temperature and magnetic-field
dependence. In Sec.~\ref{sec:bernal}, we apply the theory to Bernal bilayer graphene
and discuss the crossover between electron- and phonon-dominated
thermal quantum oscillations. Finally, Sec.~\ref{sec:conclusion} summarizes our results
and discusses possible extensions.

\section{Microscopic Framework}\label{sec:microscopics}
\subsection{Model}\label{subsec:microscopic model}

To capture the oscillatory phonon contribution to the thermal conductivity, we adopt a minimal model of electrons interacting with 
acoustic phonons in the presence of  disorder  and 
a quantizing magnetic field.  The full Hamiltonian of this system  reads
\begin{equation}
H = H_{\rm el} + H_{\rm ph} + H_{\rm e\text{-}ph} +  H^{\rm dis}_{{\rm e}}+H^{\rm dis}_{\rm ph}.
\label{eq:H_full}
\end{equation}
 \noindent Throughout the theoretical derivation, we
  {use} units 
  {in which} $\hbar=k_B=1$. Here, $H_{\rm el}$ describes two-dimensional (2D) noninteracting electrons  in the presence of a magnetic  field:
\begin{equation}
H_{\rm el}
= \int d^{2}r\;
\psi^{\dagger}(\mathbf{r})\,
\varepsilon\!\left(\mathbf{k} - e\,\mathbf{A}(\mathbf{r})\right)
\psi(\mathbf{r}),
\label{eq:Hel_general}
\end{equation}
with
$\varepsilon(\mathbf{k}) = k^{2}/(2m^\ast)$ for the parabolic band. 
 We consider the Landau gauge $\mathbf{A}=(0,Bx,0)$, for which the single-particle eigenfunctions take the form
\begin{align}\label{eq:LLeigen}
\begin{split}
&\phi_{n,k_y}(\br)=\frac{e^{ik_y y}}{\sqrt{L}}\,\chi_n(x-X),\\
&\chi_n(\ell_B t)=\frac{e^{-t^2/2}H_n(t)}
{\sqrt{2^n n!\sqrt{\pi}\,\ell_B}}, \qquad t\equiv \frac{x-X}{\ell_B}.
\end{split}
\end{align}

Here, $X \equiv k_y \ell_B^2$ is the guiding-center coordinate, $L$ is the sample size in the $y$ direction,
{$k_y=2\pi j/L$ is quantized due to periodic boundary conditions with $j\in\mathbb{Z}$},
$\ell_B=\sqrt{1/(eB)}$ is the magnetic length, and
$H_n(x)$ is the $n$th Hermite polynomial.
Then  the free‐electron part becomes  
\begin{equation}
    H_{\textrm{el}}=\sum_{n,k_y}(n+\frac{1}{2})\omega_cc^\dag_{n,k_y} c_{n,k_y},
\end{equation}
  where $c_{n,k_y}^\dagger$ creates an electron in the $n^{\rm th}$ Landau level  with the guiding‐center momentum $k_y$ and cyclotron frequency $\omega_c$. 

 The free phonon part,
\begin{equation}
H_{\rm ph} = \sum_{\mathbf{q}}  \Omega_{\mathbf{q}} a_{\mathbf{q}}^\dagger a_{\mathbf{q}}, \quad \Omega_{\mathbf{q}} = v_s|\mathbf{q}|,
\end{equation}
describes longitudinal acoustic phonons  with velocity $v_s$. Here, $\mathbf q$ denotes the phonon wave vector,
which we refer to as momentum in units of $\hbar$.
For simplicity, we consider 2D phonons.

Next, $H_{\rm e\text{-}ph}$ describes the
electron–phonon coupling
of the deformation‐potential type.
 The phonon displacement field can be expressed as a superposition of plane waves,
\begin{eqnarray}
\mathbf{u}(\mathbf r)
&=& \sum_{\mathbf q}{\bf e}_{\bq}\,u_{\mathbf q}\,e^{i\mathbf q\cdot\mathbf r},\,
u_{\mathbf q}
= \sqrt{\frac{1}{2\,\rho\,\mathcal A\,\Omega_{\mathbf q}}}
\bigl(a_{\mathbf q}+a_{-\mathbf q}^\dagger\bigr),
\end{eqnarray}
where ${\bf e}_{\bq} $ 
is the phonon polarization vector, $\rho$ is the
two-dimensional mass density (mass per unit area),
$\mathcal{A}$ is the system area, and $\Omega_{\mathbf{q}}$ is the phonon frequency.
The corresponding deformation potential is then given by  
\begin{eqnarray}
V_{\rm def}(\mathbf r)
= C\,\nabla\!\cdot\!\mathbf u(\mathbf r)
= C\sum_{\mathbf q}(i\mathbf q\!\cdot\!{\bf e}_{\bq} )
\,u_{\mathbf q}\,e^{i\mathbf q\cdot\mathbf r},\label{DP}
\end{eqnarray}
where $C$ is the deformation potential constant. 
Electronic screening can, in principle, modify the momentum
dependence of the deformation-potential interaction
\cite{levinson:book}. Here, we neglect screening and
treat $C$ as a phenomenological parameter ~\footnote{
For a nondegenerate band extremum at the $\Gamma$ point,
the deformation-potential interaction is predominantly
isotropic and subject to electronic screening, which
can modify the temperature dependence of transport
coefficients. In systems with degenerate band extrema,
such as Bernal bilayer graphene considered in
Sec.~\ref{sec:bernal}, the electron--phonon interaction
may also contain substantial anisotropic components
that are not subject to conventional Coulomb screening.}.

 Projecting 
 the potential in Eq.~\eqref{DP} onto the $n^{\rm th}$ Landau-level manifold 
 yields
\begin{eqnarray}
&&H_{\rm e\text{-}ph}
=
\sum_{\substack{n,n'\\k_yk_y',\mathbf q}}
\bigl\langle n',k_y' \bigr|
V_{\rm def}(\mathbf r)
\bigl| n,k_y \bigr\rangle\,
c_{n',k_y'}^\dagger c_{n,k_y}
\\\nonumber
&&=
\frac{i}{\sqrt{\mathcal A}}
\sum_{\substack{n,n'\\k_yk_y',\mathbf q}}
g_{\rm ph\text{-}el}\sqrt{q}\,
J_{n,n',k_y,k_y'}(\mathbf q)\,
c_{n',k_y'}^\dagger c_{n,k_y}\,
\bigl(a_{\mathbf q}+a_{-\mathbf q}^\dagger\bigr)\,,
\label{eq:HephLL}
\end{eqnarray}
where 
\begin{equation}
g_{\rm ph\text{-}el}
= 
C
\sqrt{\frac{1}{2\,\rho\,
\,v_s}}
\label{eq:g-elph}
\end{equation}
is
the effective coupling and 
\begin{equation}
J_{\substack{n,n'\\k_yk_y'}}(\mathbf q)
=
\int d^2r\;
\phi_{n',k_y'}^*(\mathbf r)\,
e^{i\mathbf q\cdot\mathbf r}\,
\phi_{n,k_y}(\mathbf r)
\label{Jdef}
\end{equation}
is the Landau-level form factor. Its explicit form is obtained by substituting the Landau-gauge eigenfunctions
$\phi_{n,k_y}(\mathbf r)$ into Eq.~\eqref{Jdef}, which yields 
\begin{widetext}
\begin{eqnarray}
J_{\substack{n,n'\\k_yk_y'}}(\mathbf q)
&&=\frac{1}{L}
\int d{  y}\,e^{i(q_y {   -k_y + k_y'}){  y}}
\int d{  x}\,\chi_n({x} - X)\chi_{n'}\bigl({x} - X'\bigr)e^{i {  q_x x}}
\nonumber\\
&&=\delta_{\,k_y',\,k_y - q_y}
\int d{  x}\;
\chi_n({  x} - X)\,e^{i q_x x}\,\chi_{n'}\bigl({  x} - X + q_y\ell_B^2\bigr).
\end{eqnarray}
\end{widetext}
The $y$-integration enforces momentum conservation along the translationally invariant direction, yielding $k_y' = k_y - q_y$ and hence $X' = X - q_y \ell_B^2$.
In 
what follows,
we 
focus on the limit where the magnetic field is so strong  that the Landau levels are completely non-overlapping. 
We further assume that the temperature is sufficiently low that the characteristic phonon energy is much smaller than the cyclotron energy, allowing us to neglect inter-Landau-level transitions. We therefore retain only the diagonal contribution 
$n=n'$.
By shifting $x$ with respect to the midpoint $(X+X')/2$, the diagonal matrix element becomes
\begin{align}
\begin{split}
&J_{\substack{n,n\\k_y k_y'}}(\bq)
=\delta_{k_y',k_y-q_y}\,e^{iq_x(X+X')/2}J_n(q),\\
&J_n(q)=e^{-s/2}L_n(s),\qquad s\equiv\frac{q^2\ell_B^2}{2},
\end{split}
\label{eq:exact_diagonal}
\end{align}
where $L_n$ is the 
Laguerre polynomial and $q^2=q_x^2+q_y^2$. The guiding-center phase cancels from the squared matrix element.

In
the strong-field regime considered below,
the electronic response is dominated by the
highest partially filled Landau level $N$.
For $N\gg1$, the corresponding diagonal form
factor takes the semiclassical form  \cite{raikh:1993,Aleiner1995}:
\begin{equation}
|J_N(\bq)|^2=\mathcal{J}_0^2(qR_c),
\label{eq:semiclassical_form_factor}
\end{equation}
where $\mathcal{J}_0$ is the zeroth-order Bessel
function, 
$R_c=v_F/\omega_c$ is the cyclotron
radius, 
and $v_F$ is the Fermi velocity.

Finally,
$H^{\rm dis}_{\rm e}$ and $H^{\rm dis}_{\rm ph}$
account
for the effects of disorder on electrons and phonons, respectively.
The electronic part describes 
the coupling of the electron density to a static random potential $V(\textbf{r}-\textbf{r}_i)$: 
\begin{equation}
    H^{\rm dis}_{\rm e}=
    \sum_{\substack{n,n'\\k_yk_y',\textbf{r}_i}}\bra{n',k_y'}V(\textbf{r}-\textbf{r}_i)\ket{n,k_y}c^{\dagger}_{n'k_y'}c_{nk_y},
\end{equation}
where 
impurities  are located at $\textbf{r}_i$.
To model uncorrelated, short-range impurities, we assume that $V(\mathbf{r})$ follows a Gaussian white-noise distribution with zero mean  
and 
delta-function correlation function
\begin{eqnarray}
W(\br-\br')=\langle V(\mathbf{r})V(\mathbf{r}')\rangle
&=&
V_0^2\,\delta(\mathbf{r}-\mathbf{r}'),
\label{whitenoise}
\end{eqnarray}
where the disorder strength is
\begin{eqnarray}
V_0^2=\frac{1}{2\pi\,\rho_F\,{\tau_s}},
\end{eqnarray}
where $\rho_F$ is the zero-field electronic density of states at the Fermi
energy and ${\tau_s}$ is the corresponding zero-field elastic scattering time  due to
short-range disorder.

In the temperature range of interest--from sub-Kelvin to a few Kelvin--phonons are scattered mostly by the sample boundaries. In lieu of describing boundary scattering implicitly, we model it by a phenomenological relaxation term in the corresponding Boltzmann equation, described in the next section.

 \subsection{
 Boltzmann equation for phonons}
 \label{subsec:conductivity}

To connect the microscopic electron--phonon scattering
discussed above with macroscopic heat transport, we use
the semiclassical Boltzmann equation for two-dimensional
phonons coupled to a two-dimensional electron gas in a
quantizing magnetic field. We assume that the electrons
remain in local thermal equilibrium at temperature
$T(\br)$ and act as a thermal bath for phonons. We will come back and examine the validity of this assumption in Sec.~\ref{sec:bernal} and App.~\ref{app:heat bath}. 
The effects of elastic disorder on the electrons are
incorporated through the self-consistent Born approximation
(SCBA), including the corresponding vertex corrections,
as discussed below. For a temperature gradient
$\boldsymbol{\nabla}T$ along the $x$-axis, the linearized
Boltzmann equation reads
\begin{eqnarray}
-v_{\bq,x} \frac{\partial T(x)}{\partial x}  \frac{{\Omega_\bq}}{T} \frac{\partial n_B(\Omega_\bq)}{\partial\Omega_\bq}  =I_{\rm dis}[n_\bq] +I_{\rm ph-el}[n_\bq],\label{BE}
\end{eqnarray}
where $\Omega_\bq$ is the phonon dispersion, $\mathbf{v}_\bq$ is the phonon group velocity, $n_B(\Omega_\bq)$ is the Bose function, $n_\bq\equiv n(\bq,\br)$ is the non-equilibrium phonon distribution, and $I_{\rm dis}{[n_\bq]}$ and $I_{\rm ph-el}{[n_\bq]}$ are the collision integrals describing scattering of phonons by disorder and by electrons, respectively.

The phonon--electron collision integral can be
derived within the Keldysh formalism
\cite{rammer:1986}. In the quasiparticle
approximation, it is given by
\begin{equation}
I_{\rm ph-el}[n_\bq]
=
i\left[
\Sigma_\bq^<(1+n_\bq)
-\Sigma_\bq^>n_\bq
\right],
\label{eq:phonon_keldysh_collision}
\end{equation}
where $\Sigma_\bq^{<,>}$ are the lesser and
greater phonon self-energies evaluated on the phonon mass-shell,
$\omega=\Omega_\bq$. To second order in the
deformation-potential coupling,
\begin{equation}
\Sigma_\bq^{R,<,>}(\omega)
=
|g_{\rm ph-el}|^2q\,
\Pi^{R,<,>}(\bq,\omega),\label{Sigma}
\end{equation}
where $\Pi^{R,<,>}$ are the corresponding
components of the disorder-averaged electronic
polarization function.

Since 
electrons are in local thermal
equilibrium, the components of the polarization function satisfy the detailed-balance relation
\begin{equation}
\Pi_\bq^>(\omega)
=
e^{\omega/T(\br)}\Pi_\bq^<(\omega).
\end{equation}
According to Eq.~\eqref{Sigma}, the phonon self-energies also satisfy
the same relation
\begin{equation}
\Sigma_\bq^>(\omega)
=
e^{\omega/T(\br)}\Sigma_\bq^<(\omega),
\end{equation}
together with
\begin{equation}
\Sigma_\bq^>(\omega)-\Sigma_\bq^<(\omega)
=
2i\,{\rm Im}\,\Sigma_\bq^R(\omega).
\end{equation}
Combining these relations, we obtain
\begin{align}
\Sigma_\bq^<(\omega)
&=
2i\,n_B(\omega)
{\rm Im}\,\Sigma_\bq^R(\omega),
\\
\Sigma_\bq^>(\omega)
&=
2i\,[1+n_B(\omega)]
{\rm Im}\,\Sigma_\bq^R(\omega),
\end{align}
where $n_B(\omega)=[e^{\omega/T(\br)}-1]^{-1}$.

Substituting these expressions into
Eq.~\eqref{eq:phonon_keldysh_collision}
gives
\begin{equation}
I_{\rm ph-el}[n_\bq]
=
-\frac{1}{\tau_{\rm ph-el}(\bq)}
\left[n_\bq-n_B(\Omega_\bq)\right],
\label{Iphel}
\end{equation}
with
\begin{equation}
\frac{1}{\tau_{\rm ph-el}(\bq)}
=
-2|g_{\rm ph\text{-}el}|^2q\,
{\rm Im}\,\Pi^R(\bq,\Omega_\bq),
\label{eq:taueph}
\end{equation}
where $\Pi^R(\bq,\Omega)$ is the retarded electronic
polarization function, averaged over realizations
of short-range disorder. 
Thus, for electrons in local thermal equilibrium,
the relaxation form of the phonon--electron collision
integral follows directly from the Keldysh formalism.

We model boundary scattering of phonons  by a phenomenological relaxation term
\bea
I_{\rm dis}[n_\bq]=-\frac{n_\bq-\langle n_\bq \rangle}{\tau^0_{\rm ph}},\label{Idis}
\eea
where $\langle n_\bq \rangle$ is 
 {the} angular average of $n_\bq$ and
$\tau_{\rm ph}^0$ is the effective  {boundary-}scattering time.
In our geometry, we set
$\tau_{\rm ph}^0= L/v_s$, where $L$ is the characteristic
sample 
width and ignore the Fuchs-like enhancement factor $\ln (l_b/L)$, where $l_b\gg L$ is  {the} phonon mean-free path due to scattering by bulk disorder \cite{Fuchs:1938,Molenkamp:1995} .  
Since the non-equilibrium part of $n_\bq$ is proportional to $\mathbf{v}_\bq\cdot\boldsymbol{\nabla}T$, it vanishes on angular averaging and 
$\langle n_\bq \rangle=n_B(\Omega_\bq)$.

Solving Eq.~\eqref{BE} with the collision integrals given by Eqs.~\eqref{Iphel} and \eqref{Idis}, we obtain for the thermal conductivity
 \begin{equation}
\kappa_{\rm ph}
=
\frac{1}{T}
\int\frac{d^2 q}{(2\pi)^2}\,
\tau_{\rm ph}^{\rm tot}(\bq)\,
v_{\bq,x}^2\,
\Omega_{\bq}^2
\left(-\frac{\partial n_B(\Omega_{\bq})}
{\partial\Omega_{\bq}}\right),
\label{eq:kappa}
\end{equation}
where
\begin{equation}
\frac{1}{\tau_{\rm ph}^{\rm tot}(\bq)}
\equiv \gamma_{\rm tot}(\bq)=
\frac{1}{\tau_{\rm ph-el}(\bq)}
+
\frac{1}{\tau_{\rm ph}^0}.
\label{eq:relaxation_time}
\end{equation}
The evaluation of the phonon thermal conductivity
thus reduces to calculating the disorder-averaged
electronic polarization function entering the
phonon--electron scattering rate.

 \begin{figure*}
    \centering
    \includegraphics[width=0.8\linewidth]{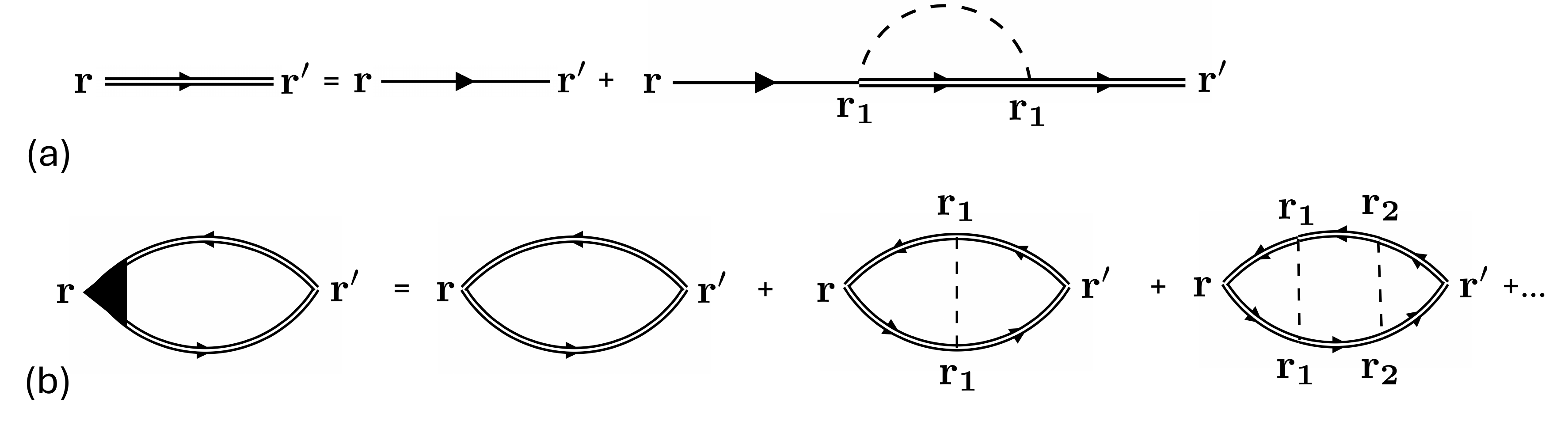}
    \caption{
(a) Diagrammatic 
representation  
for the self-consistent Born approximation of the electronic Green's function.
(b) Ladder series for the electronic
polarization function.
Single and double solid lines denote bare and
disorder-averaged electron Green's functions,
respectively. Dashed lines represent the correlation function of 
short-range disorder,
defined in Eq.~\eqref{whitenoise}.
}
\label{fig:1}
\end{figure*}

\subsection{
Phonon self-energy due to scattering by electrons} \label{subsec:genericslefenergy}

We begin by outlining the 
general
diagrammatic derivation of the phonon self-energy,
 related to the electronic polarization 
function via Eq.~\eqref{eq:taueph}.
This treatment incorporates disorder and can
be specialized to different magnetic-field regimes by
using the corresponding disorder-averaged Green's functions.

 The retarded polarization function
$\Pi^R(\br,\br',\Omega)$ describes the linear density
response to a spatially varying chemical
potential,
\begin{equation}
\delta n(\br,\Omega)
=
\int d^2r'\,
\Pi^R(\br,\br',\Omega)\,
\delta\mu(\br',\Omega).
\end{equation}
After disorder averaging, translational invariance
is restored, and the response becomes diagonal in
momentum space,
\begin{equation}
\delta n(\bq,\Omega)
=
\Pi^R(\bq,\Omega)\,
\delta\mu(\bq,\Omega).
\end{equation}

To calculate the retarded polarization function,
defined as
$\Pi^R(\br,\br',t)=-i\Theta(t)
\langle[\hat n(\br,t),\hat n(\br',0)]\rangle$,
we start from its Matsubara counterpart for a given
realization of disorder,
\begin{equation}
\begin{split}
\Pi(\br,\br',i\Omega_m)=T\sum_{\omega_j}
&G_{\rm ex}(\br,\br',i\omega_j+i\Omega_m)\\
&\times G_{\rm ex}(\br',\br,i\omega_j),
\end{split}
\label{Pidef}
\end{equation}
where $G_{\rm ex}(\br,\br',i\omega_m)$ is the exact Green's function for  a given realization of disorder. 

After analytic continuation, the imaginary part of the retarded 
polarization function becomes
\begin{widetext}
\begin{equation}
\mathcal{P}
    (\textbf{r},\textbf{r}', \Omega)=\int\frac{d\omega}{\pi}\,\Delta(\omega,\Omega)\,\im G^R_{\rm ex }(\textbf{r},\textbf{r}',\omega+\Omega)\,\im G^R_{\rm ex}(\textbf{r}',\textbf{r},\omega),\label{ImPi}
\end{equation}
\end{widetext}
 where we  defined   
\begin{eqnarray}
\label{ImpiequivR}
  \mathcal{P}(\textbf{r},\textbf{r}', \Omega) \equiv -\im{\Pi}^R(\textbf{r},\textbf{r}', \Omega)  
 \end{eqnarray}
 and
\begin{eqnarray}
 \Delta(\omega, \Omega) \equiv n_F(\omega) - n_F(\omega + \Omega).   
\end{eqnarray}
 The momentum-space counterpart of
$\mathcal{P}$, obtained after disorder averaging,
determines the phonon--electron scattering rate
through Eq.~\eqref{eq:taueph}.

Using the identity $\im G^R = (G^R - G^A)/(2i)$, we 
rewrite 
Eq.~\eqref{ImPi} as
\begin{widetext}
\bea
\mathcal{P}
    (\textbf{r},\textbf{r}', \Omega)=\int_\omega
    \left[G^R_{\rm ex }(\textbf{r},\textbf{r}',\omega+\Omega)G^A_{\rm ex}(\textbf{r}',\textbf{r},\omega)\right.
    \left.-\,G^R_{\rm ex }(\textbf{r},\textbf{r}',\omega+\Omega)G^R_{\rm ex}(\textbf{r}',\textbf{r},\omega)\right],\label{pol-1}
\eea
\end{widetext}
where we have introduced the shorthand notation 
\begin{equation}
\int_\omega \cdots
\equiv
 \frac{1}{{2}\pi}\Re
\int{d\omega}{}\,
\Delta(\omega,\Omega)\,\cdots ,
\label{eq:A0}
\end{equation}
which will be used throughout the remainder of the paper. 
$\int_{-\infty}^{\infty} d\omega\,
\Delta(\omega,\Omega)=\Omega$ at arbitrary temperature.

We now average over disorder:
\begin{widetext}
\bea
 \langle\mathcal{P}
    (\textbf{r},\textbf{r}', \Omega)\rangle&=&\int_\omega 
    \left[\langle G^R_{\rm ex }(\textbf{r},\textbf{r}',\omega+\Omega)G^A_{\rm ex}(\textbf{r}',\textbf{r},\omega)\rangle\right.\left.-\,\langle G^R_{\rm ex }(\textbf{r},\textbf{r}',\omega+\Omega)G^R_{\rm ex}(\textbf{r}',\textbf{r},\omega)\rangle\right]
    \equiv\langle\mathcal{P}^{RA}\rangle-\langle\mathcal{P}^{RR}\rangle.
    \label{pol-2}
\eea
\end{widetext}

 Disorder averaging in Eq.~(\ref{pol-2}) is performed
within the SCBA for the electronic Green's functions,
with the corresponding ladder vertex corrections to the
polarization function, as illustrated in
Fig.~\ref{fig:1}.
In the limit of  
 {a} large number of occupied Landau levels ($N\gg1$),
contributions from diagrams with crossed impurity lines
are suppressed by a factor of order $1/N$~\cite{Carra1989}.
The ladder series is summed separately in the $RA$ and
$RR$ channels. For the short-range disorder specified
in Eq.~(\ref{whitenoise}), the ladder expansion in the
$RA$ channel takes the form
 \begin{widetext}
\begin{eqnarray}
  \mathcal{P}^{RA} (\textbf{r},\textbf{r}', \Omega)
=&& \int_\omega 
\,
\left[G^R(\br,\br',\omega+\Omega)G^A(\br',\br,\omega)+
V_0^2\int d\br_1 G^R(\br,\br_1,\omega+\Omega)G^R(\br_1,\br',\omega+\Omega)G^A(\br',\br_1,\omega)G^A(\br_1,\br,\omega)+\dots\right]
\nn\\ \equiv&&\,
\mathcal{P}^{RA}_0(\br,\br',\Omega)+
\mathcal{P}^{RA}_1(\br,\br',\Omega)+\dots,
\label{ladder}
\end{eqnarray}
\end{widetext}
where  $\mathcal{P}_0^{RA}$ is the first term without vertex corrections, formed by two
disorder-averaged Green's functions, while  the subsequent terms represent
successive ladder vertex corrections.
The $RR$ series is obtained by replacing $G^A$ by $G^R$.
The spatial Fourier transform is defined as
\begin{eqnarray}
     \mathcal{P}^{R\alpha}(\textbf{q},\textbf{q}', \Omega)
    =
     \int d \textbf{r} \int d \textbf{r}' 
  e^{i\textbf{q}\textbf{r}} e^{-i\textbf{q}'\textbf{r}'}
 \mathcal{P}^{R\alpha}(\textbf{r},\textbf{r}', \Omega),\nonumber\\
 \label{eq:PolBub}
\end{eqnarray}
where $\alpha=R, A$.

\subsection{Physical regimes and dimensionless parameters}
\label{subsec:units}

There are several dimensionless parameters that characterize the 
various physical
regimes relevant to our problem. The first one,
\begin{equation}
\omega_c{\tau_s},
\end{equation}
determines whether the Landau levels are resolved.
In the strong-field regime,
$\omega_c{\tau_s}\gg1$, the Landau levels are well resolved and
phonon--electron scattering is dominated by intra-Landau-level
processes. In the weak-field regime, $\omega_c{\tau_s}\lesssim1$,
adjacent Landau levels 
overlap, and
both intra- and inter-Landau-level processes contribute. The weak-field regime has been investigated in earlier studies of disordered two-dimensional electron systems, including the effects of electron–electron interactions \cite{Aleiner1995,burmistrov2002}.

\begin{figure}[t!]
    \centering
\includegraphics[width=0.99\linewidth]{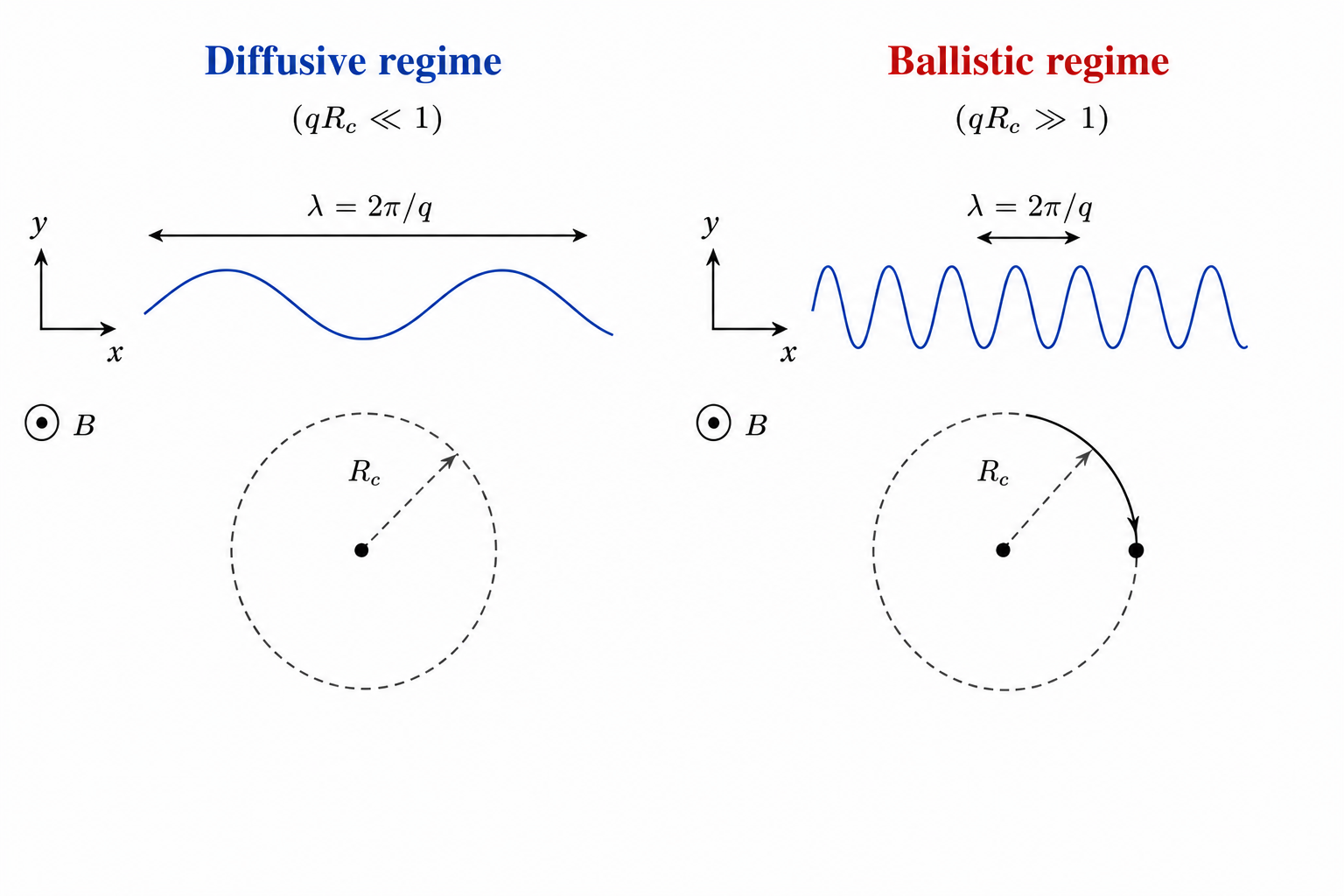}
    \caption{Illustration of the diffusive ($qR_c\ll1$) and ballistic ($qR_c\gg1$) regimes. The blue sinusoidal curve represents an acoustic phonon with wavelength $\lambda=2\pi/q$, while the dashed circle denotes the cyclotron orbit of radius $R_c$.
For $qR_c\ll 1$ ($\lambda\gg R_c$), the phonon wavelength is much larger than the cyclotron radius and therefore cannot resolve the electron motion around an individual cyclotron orbit. 
For $qR_c\gg1$ ($\lambda\ll R_c$), the phonon wavelength is shorter than the cyclotron radius and resolves the electron motion within a single cyclotron orbit.
These two limits correspond to the diffusive and ballistic regimes, respectively.
    \label{fig:2}}
\end{figure}

The second
parameter characterizes the spatial scale probed
by the phonons. It is given by
\begin{equation}
z=qR_c,
\label{eq:zdefinition}
\end{equation}
where  $R_c$ is the cyclotron radius. For $z\ll1$, the
phonon wavelength is long compared with the cyclotron radius, and 
phonons do 
not resolve the electron motion within a cyclotron orbit.
This defines the diffusive regime (see left panel of Fig.~\ref{fig:2} for illustration). In the opposite limit, $z\gg1$,
phonons probe 
length scales shorter than the cyclotron radius,
corresponding to the ballistic regime (see the right panel of Fig.~\ref{fig:2} for illustration). Importantly, this
diffusive--ballistic classification is distinct from the
strong--weak-field classification defined by $\omega_c{\tau_s}$. Thus,
even for well-resolved Landau levels, $\omega_c{\tau_s}\gg1$, the
relevant phonons may probe either the diffusive or the ballistic
regime depending on their momentum.

To analyze thermal transport, 
it is convenient to introduce the
dimensionless phonon momentum
\begin{equation}
u=\frac{v_s q}{T},
\label{udefinition}
\end{equation}
so that the thermally relevant phonons have $u=O(1)$. We also define
\begin{equation}
a=\frac{TR_c}{v_s},
\label{eq:adefinition}
\end{equation}
in terms of which
$z=qR_c=au.$ The parameter $a$ therefore determines which electronic length scale is predominantly sampled by
the thermal phonons: $a\ll1$ corresponds to the diffusive regime,
whereas $a\gg1$ corresponds to the ballistic regime.

Within the diffusive regime, a further dimensionless parameter becomes
important,
\begin{equation}\label{eq:d-difinition}
d=\frac{D_N}{v_sR_c},
\end{equation}
where $D_N$ is the diffusion coefficient of electrons with energies within the $N^{\rm th}$ disorder-broadened  Landau level.

For convenience, we express energies in units of the
Bloch--Gr\"uneisen  temperature~\cite{Ziman1960},
\begin{equation}
T_{\rm BG}=2v_s k_F,
\end{equation}
which 
separates the elastic and inelastic regimes of electron-phonon interaction.
We focus on the  regime
\begin{equation}
T,\Omega_{{\mathbf{q}}}
\ll T_{\rm BG},
\end{equation}
where phonon--electron scattering is governed by long-wavelength
acoustic phonons.
For analytic results, 
we also assume $T \ll \omega_c$, so that thermal averaging does not wash out the separation between adjacent Landau levels.  
When evaluating
the electronic Green's functions at the Fermi energy, we further 
assume 
$T,\Omega\ll\min\{\Gamma,2\Gamma-|E_F-E_N|\}$,
ensuring that the relevant energy window lies well
within the broadened Landau level.
Since $a = (v_F/v_s)(T/\omega_c)$, $a$ can still be of order 
or larger than unity  
because $v_F \gg v_s$.

Finally, we introduce the Landau-level filling factor
\begin{equation}
\nu=\frac{E_F^0}{\omega_c},
\label{nudefinition}
\end{equation}
where, for the parabolic dispersion,
\begin{equation}
E_F^0=\frac{k_Fv_F}{2}
\end{equation}
 is the Fermi energy at zero field. 
 In terms of  $T_{\rm BG}$, the Fermi energy can then be  written as
\begin{equation}
E_F^0=\frac{v_F}{4v_s}T_{\rm BG}.
\end{equation}
Combining these relations with $R_c=v_F/\omega_c$, the dimensionless
variables introduced above satisfy
\begin{equation}\label{eq:zau}
z=au=\frac{4Tu\nu}{T_{\rm BG}}.
\end{equation}

Throughout the following, we use $T_{\rm BG}$ as the natural energy
scale. In two dimensions, $\kappa_{\rm ph}$ has dimensions of energy, and we therefore express it in units of
$T_{\rm BG}$.

\section{Phonon self-energy due to scattering by electrons in the topmost Landau level}\label{Sec:strong-field}

In the strong-field limit, $\omega_c{\tau_s}\gg1$,
phonon--electron scattering is dominated by
intra-Landau-level scattering processes, allowing us to project
the electronic response onto the highest partially
filled Landau level. To evaluate the corresponding
phonon self-energy, we first determine the
disorder-averaged electronic Green functions
and then calculate the polarization function in the ladder approximation.

\subsection{Disorder-averaged Green functions  in the self-consistent Born approximation}

The disorder-broadened Landau-level structure has been extensively studied within the 
SCBA
\cite{ando1974,ando1982}
and beyond
\cite{raikh:1993}.
For completeness, we briefly review the SCBA treatment 
below.

The disorder-averaged
electron Green's function is written in the Landau-level basis as 
\begin{equation}
 G^{R/A}(\mathbf{r}', \mathbf{r}, \omega)
= \sum_n  \frac{L}{2\pi}\int d k_y \,
\phi_{n,k_y}^*(\mathbf{r}') \, \phi_{n,k_y}(\mathbf{r}) \,
g_n^{R/A}(\omega),
\label{eq:GFLLexpansion}
\end{equation}
where $\phi_{n,k_y}(\mathbf{r})$ 
is the 
wavefunction in the Landau gauge, defined in Eq.~\eqref{eq:LLeigen},
and $g_n^{R/A}(\omega)$ is the disorder-averaged Green's function for the $n^{\rm th}$ Landau level.

In the strong-field regime, the low-energy electronic response is
dominated by the highest partially filled Landau level $N$. Within 
SCBA,
the $N^{\rm th}$ level
Matsubara Green's function is given by ~\cite{ando1974}
\begin{eqnarray}\label{eq:GF}
g_N(i\omega_m)=\frac{i\omega_m-E_N+E_F\pm\sqrt{(i\omega_m-E_N+E_F)^2-4\Gamma^2}}{2\Gamma^2}\,,\nonumber\\
\end{eqnarray}
where $E_N = \left(N + \tfrac{1}{2}\right)\omega_c$ denotes the $N$th Landau-level energy, $E_F$ is the chemical potential at the given magnetic field, and 
\begin{equation}
    \Gamma=\sqrt{\frac{\omega_c}{2\pi{\tau_s}}}{\propto \sqrt{B}}\label{eq:Gamma}
\end{equation} is the Landau level broadening 
due to disorder~\cite{ando1974}. 

After analytic continuation, $i\omega_m\rightarrow\omega+i0^+$, the
retarded Green's function  within the disorder-broadened Landau level, i.e., for
\begin{equation}
|\omega-E_N+E_F|<2\Gamma,
\end{equation}
takes the following form
\begin{equation}\label{g<}
g_N^R(\omega)
=
\frac{
\omega-E_N+E_F
-i\sqrt{4\Gamma^2-(\omega-E_N+E_F)^2}
}
{2\Gamma^2},
\end{equation}
while the advanced Green's function is
$g_N^A(\omega)=[g_N^R(\omega)]^*$.

The imaginary part of Eq.~\eqref{g<} gives the
disorder-broadened density of states,
\begin{equation}\label{eq:DOS}
\rho_N(\omega)
=
-\frac{1}{\pi}\operatorname{Im}g_N^R(\omega)
=
\frac{
\sqrt{4\Gamma^2-(\omega-E_N+E_F)^2}
}
{2\pi\Gamma^2},
\end{equation}
for $|\omega-E_N+E_F|<2\Gamma$, and vanishes outside this interval.
Thus, within SCBA each Landau level acquires a semicircular density of
states with half-width $2\Gamma$.

Outside the disorder-broadened Landau level,
$|\omega-E_N+E_F|>2\Gamma$, the Green's function is purely real.
Choosing the branch with the correct asymptotic behavior,
$g_N^R(\omega)\sim(\omega-E_N+E_F)^{-1}$ for large $|\omega|$, gives
\begin{widetext}
\begin{equation}
g_N^R(\omega)
=
\frac{
\omega-E_N+E_F
-\operatorname{sgn}(\omega-E_N+E_F)
\sqrt{(\omega-E_N+E_F)^2-4\Gamma^2}
}
{2\Gamma^2}.
\end{equation}
\end{widetext}

These disorder-averaged Green's functions provide the electronic
propagators entering the polarization 
function. 
 
\subsection{Evaluation of the polarization function}\label{polarization bubble-strong}

We now evaluate the disorder-averaged polarization function derived in
Sec.~\ref{subsec:genericslefenergy}, using the strong-field Green's
functions obtained 
in the previous section. Upon projecting the 
electron Green's functions
onto
the highest partially filled Landau level $N$,
only the diagonal form-factor $J_N(\bq)$,
defined in Eq.~\eqref{eq:semiclassical_form_factor},
enters the polarization function. The ladder series is thus reduced to a geometric one, which can be readily summed.

Although the single-particle Green's function in a magnetic field is
not translationally invariant, the gauge-dependent phases cancel in
the polarization function. After disorder averaging,  
$\mathcal{P}$
therefore depends only on the relative coordinate, and its Fourier
transform 
becomes diagonal in the momentum space:
\begin{equation}
\mathcal{P}^{RA}(\mathbf{q},\Omega) = \int d^2\mathbf{r} \, e^{i\mathbf{q}\cdot\mathbf{r}} \, \mathcal{P}^{RA}(\mathbf{r},\mathbf{0},\Omega).
\end{equation}
The polarization bubble without vertex corrections takes the form (see App.~\ref{app:B} for the derivation):
\begin{equation}
\begin{split}
    \mathcal{P}_0^{RA}(\mathbf q,\Omega)
   =
\frac{1}{{ 2\pi\ell_B^2
}}\int_\omega
|J_N(\mathbf q)|^2
g_N^R(\omega+\Omega)g_N^A(\omega),
\end{split}
    \label{P0}
\end{equation}
where $|J_N(\mathbf q)|^2=\mathcal{J}^2_0(qR_c)$, as  defined in Eq.~\eqref{eq:semiclassical_form_factor}.

 To account for multiple impurity scattering, we sum the ladder vertex
corrections shown in Fig.~\ref{fig:1}. For either the $RA$
or $RR$ channel, the resulting series is
\begin{widetext}
 \begin{equation}
\mathcal{P}^{R\alpha}(\mathbf q,\Omega)
=
\frac{1}{ 2\pi\ell_B^2}\int_\omega
|J_{N}(\mathbf q)|^2
g_N^R(\omega+\Omega)g_N^\alpha(\omega)
\left[
1+
|J_{N}(\mathbf q)|^2\Gamma^2
g_N^R(\omega+\Omega)g_N^\alpha(\omega)
+\cdots
\right].
\end{equation}
\end{widetext}
 Summing the geometric series and denoting 
$\mathcal{P}=
\mathcal{P}^{RA}-\mathcal{P}^{RR}$, we obtain
\begin{equation}
\begin{split}
\mathcal{P}(\bq,\Omega)
=\frac{1}{ 2\pi\ell_B^2}
\int_\omega
\Bigg[
&
\frac{
|J_N(\bq)|^2
g_N^R(\omega+\Omega)g_N^A(\omega)
}{
1-|J_N(\bq)|^2\Gamma^2
g_N^R(\omega+\Omega)g_N^A(\omega)
}
\\
-&
\frac{
|J_N(\bq)|^2
g_N^R(\omega+\Omega)g_N^R(\omega)
}{
1-|J_N(\bq)|^2\Gamma^2
g_N^R(\omega+\Omega)g_N^R(\omega)
}
\Bigg].
\end{split}
\label{Pi}
\end{equation}
As shown in Appendix \ref{app:number}, the polarization
function $\mathcal{P}(\bq,\Omega)$ satisfies  
particle-number conservation,  
expressed as
$ P(\mathbf0,\Omega)=0$. 
Using
Eq.~\eqref{eq:taueph}, 
we then obtain the
phonon--electron scattering rate
\begin{equation}
\gamma_{\rm ph\text{-}el}(\bq)
\equiv
\frac{1}{\tau_{\rm ph\text{-}el}(\bq)}
=
2\left|g_{\rm ph\text{-}el}\right|^2\,q\,
\mathcal{P}(\bq,\Omega_\bq),
\,
\Omega_\bq=v_s q.
\label{eq:Pelph_general}
\end{equation}

 We now focus on the
low-frequency
regime,
where the characteristic phonon frequencies 
satisfy $\Omega_q
\ll\Gamma$.
As discussed in Sec.~\ref{subsec:units}
(see also Fig.~\ref{fig:2}),
we will also distinguish two 
limits within the low-frequency regime:
the diffusive ($qR_c\ll1$) and ballistic
($qR_c\gg1$) 
ones,
analyzed separately below.

\begin{figure}
    \centering
    \includegraphics[width=\linewidth]{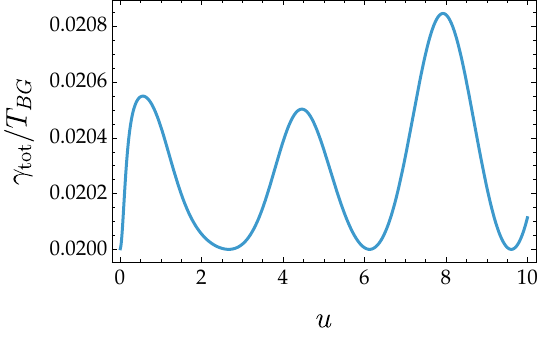}
    \caption{ Total phonon scattering rate $\gamma_{\rm tot}(\bq)$,
    as given by Eq.~\eqref{eq:relaxation_time},   
    normalized by
$T_{\rm BG}$,  
as a function of the dimensionless phonon momentum
$u=v_s q/T$.
 The phonon--electron
scattering rate exhibits a sequence of zeros whenever $qR_c$
coincides with a zero of the Landau-level form factor
$\mathcal J_0(qR_c)$. The total scattering rate remains finite at
these momenta because of the momentum-independent background
scattering, approaching the boundary-scattering rate, ${\gamma_0}
$, at each zero.
To illustrate this behavior, we take
$\nu=9.01$, $T=0.025T_{\rm BG}$,
${\tau_s}=1.6/T_{\rm BG}$, and $\tau_0=50/T_{\rm BG}$.
}
    \label{fig:3}
\end{figure}

\paragraph{Diffusive 
limit.}

In the diffusive limit, $qR_c\ll1$, the diagonal Landau-level form
factor, Eq.~\eqref{eq:semiclassical_form_factor}, can be expanded as
\begin{equation}\label{eq:JNsmallq}
|J_N(q)|^2
=
1-\frac{q^2R_c^2}{2}.
\end{equation}
Substituting this expression
into the ladder-resummed polarization function  and
expanding to leading order in $q^2$ and $\Omega$ yields, for the
chemical potential at the center of the Landau level ($E_F=E_N$) \cite{Gornyi:2004},
\begin{equation}
\mathcal{P}(\bq,\Omega)
=\frac{1}{2\pi^2\ell_B^2\Gamma}
\frac{\Omega D_Nq^2}
{(D_Nq^2)^2+\Omega^2},
\label{Pdiff}
\end{equation}
where
\begin{equation}
D_N=R_c^2\Gamma\propto B^{-3/2}\label{DN}
\end{equation}
is the diffusion coefficient within the 
highest 
partially filled
Landau level. A detailed derivation of Eq.~\eqref{Pdiff} is given in
Appendix~\ref{app:diff}.

It is 
instructive to compare $D_N$ with the zero-field diffusion
coefficient, $D_0=v_F^2{\tau_s}/2$. Using
$R_c=v_F/\omega_c$ and
$\Gamma=\sqrt{\omega_c/(2\pi{\tau_s})}$, we find
\begin{equation}
D_N
=
D_0\sqrt{\frac{2}{\pi}}\,
\frac{1}{(\omega_c{\tau_s})^{3/2}}
\ll D_0,
\end{equation}
where the last inequality follows from the strong-field condition
$\omega_c{\tau_s}\gg1$. Hence 
the electron diffusion coefficient within the $N^{\rm th}$ Landau level 
is strongly suppressed by 
the  magnetic field.

This suppression is similar to, but distinct from, that
in a classically strong magnetic field, for which
\begin{equation}
D(B)=\frac{R_c^2}{2{\tau_s}}
=\frac{D_0}{(\omega_c{\tau_s})^2}\ll D_0.
\end{equation}
In both cases, electrons undergo rapid cyclotron motion,
while disorder induces much slower diffusion of their guiding
centers, with a characteristic jump length set by $R_c$.
The distinction lies in the characteristic time between jumps.
In a classically strong field, this time remains set by the zero-field
scattering time ${\tau_s}$, whereas in a quantizing field,
it is set by the inverse Landau-level width, $ {\sim}\Gamma^{-1}$.

\paragraph{Ballistic limit.} 
We now turn to the opposite limit, $qR_c\gg1$, where the phonon probes
length scales shorter than the cyclotron radius and can therefore
resolve the electron motion along an individual cyclotron orbit.  For
$qR_c\gg1$, the envelope decays as
\begin{equation}
\mathcal{J}_0^2(qR_c)\sim\frac{1}{qR_c}\ll1,
\end{equation}
up to 
an oscillatory factor.

The smallness of the form factor also suppresses the impurity-ladder
vertex corrections. In the ballistic limit, the quantities
$\mathcal{J}_0^2(qR_c)\Gamma^2 g_N^R g_N^\alpha$ entering the
denominators of Eq.~\eqref{Pi} are small. We may therefore expand
\begin{equation}
\frac{1}{
1-\mathcal{J}_0^2(qR_c)\Gamma^2 g_N^R g_N^\alpha
}
{=}
1+
\mathcal{J}_0^2(qR_c)\Gamma^2 g_N^R g_N^\alpha,
\end{equation}
where $\alpha=A,R$. 
Since each term in Eq.~\eqref{Pi} already contains an overall factor of 
$\mathcal{J}_0^2(qR_c)$, the vertex correction generated by the
second term in this expansion is of order
$\mathcal{J}_0^4(qR_c)$. Keeping only the leading contribution, we
therefore obtain
\begin{align}
\mathcal{P}(\bq,\Omega)
&{=}
\frac{\mathcal{J}_0^2(qR_c)}{ 2\pi\ell_B^2}
\int_\omega
g_N^R(\omega+\Omega)
\left[
g_N^A(\omega)-g_N^R(\omega)
\right].
\label{eq:ballistic_bare}
\end{align}
For $\Omega,T\ll\Gamma$, the Green's functions vary only weakly over
the frequency window selected by $\Delta(\omega,\Omega)$. At the
center of the Landau level, $E_F=E_N$, their values at the Fermi
energy are
\begin{equation}
g_N^R(0)=-\frac{i}{\Gamma},
\qquad
g_N^A(0)-g_N^R(0)=\frac{2i}{\Gamma},
\end{equation}
and hence
\begin{equation}
g_N^R(0)
\left[g_N^A(0)-g_N^R(0)\right]
=
\frac{2}{\Gamma^2}.
\end{equation}
Using the definition of $\int_\omega$ in Eq.~\eqref{eq:A0} and
$\int d\omega\,\Delta(\omega,\Omega)=\Omega$, we therefore obtain
\begin{equation}
\int_\omega
g_N^R(\omega+\Omega)
\left[
g_N^A(\omega)-g_N^R(\omega)
\right]
=
\frac{\Omega}{\pi\Gamma^2}.
\end{equation}
Accordingly, the polarization  function in the ballistic regime becomes
\begin{equation}
 \mathcal{P}(\bq,\Omega)
=
\frac{\Omega}{2\pi^2\ell_B^2\Gamma^2}
\mathcal{J}_0^2(qR_c).
\label{Pball}
\end{equation}
Thus, in contrast to the smooth diffusive response, the ballistic
polarization function 
oscillates in the momentum space on the scale of $R_c^{ {-1}}$
due to the form factor $\mathcal{J}_0^2(qR_c)$. Consequently,
both $\mathcal{P}(\bq,\Omega)$ and the phonon--electron scattering rate
$\gamma_{\rm ph\text{-}el}(\bq)$ vanish at the zeros of $\mathcal{J}_0(qR_c)$,
corresponding to momenta at which the coupling of the phonon to the
cyclotron orbit is suppressed. 

The oscillatory momentum dependence of $ \mathcal{P}(\bq,\Omega)$  has a notable consequence for the polarization function in  the real space:
\begin{equation}
\mathcal{P}(\br,\Omega)  =
\frac{\Omega}{ 4\pi^3\Gamma^2\ell_B^2}
\int^\infty_0 dq q J_0(qr) J_0^2(qR_c).\label{Pr}
\end{equation}
 By a general property of integrals of products of Bessel functions \cite{Watson,Prudnikov,Covey:2025}, the integral in Eq.~\eqref{Pr}
 vanishes unless   an isosceles triangle
with two sides of length $R_c$ and base $r$ can be
formed, i.e., unless $0<r<2R_c$.
 Explicitly,
\begin{equation}
\mathcal{P}(\br,\Omega)
=
\frac{\Omega}{{ 2\pi^4}\Gamma^2\ell_B^2r}
\frac{\Theta(2R_c-r)}
{\sqrt{(2R_c)^2-r^2}}
.
\end{equation}
Geometrically,  
this means that a local perturbation of the potential energy
at $r=0$ affects the electron density only within the disk of radius $2R_c$,
which is the region covered by all cyclotron orbits passing through the
origin.

In a real sample, however, phonon--electron scattering competes with
other phonon-relaxation mechanisms, most importantly boundary
scattering, so that the total scattering rate $\gamma_{\rm tot}(\bf q)$ is the sum of the phonon-electron and boundary ones, as specified by Eq.~\eqref{eq:relaxation_time}.
Consequently, while 
 the phonon-electron scattering rate vanishes at momenta corresponding to the zeroes of the Bessel function,
the 
total 
one remains finite,
as shown in Fig.~\ref{fig:3}.
These minima in the total phonon scattering rate give rise to
enhanced contributions to the phonon thermal conductivity, as
discussed in Sec.~\ref{thermal-general}.

\paragraph{General expression for arbitrary $qR_c$.}

The diffusive [Eq.~\eqref{Pdiff}] and ballistic
[Eq.~\eqref{Pball}] results describe the two asymptotic limits
$qR_c\ll1$ and $qR_c\gg1$, respectively.
To describe the crossover between these regimes,
we return to the general expression for the polarization
function, Eq.~\eqref{Pi}, retaining the full semiclassical
form factor $|J_N(q)|^2=\mathcal{J}_0^2(qR_c)$
without expanding it in $qR_c$.
As before, we work in the low-frequency limit
$\Omega\ll\Gamma$. 
Introducing the shorthand notation
$\bar g^{R,A}\equiv g_N^{R,A}(\Omega)$ and
$g^{R,A}\equiv g_N^{R,A}(0)$, 
the ladder-resummed polarization function in Eq.~\eqref{Pi} can be written as
\begin{equation}
\mathcal{P}(\bq,\Omega)
=
\frac{\Omega}{4\pi^2\ell_B^2}
\Re\left[
\mathcal A(q)\,
\mathcal{J}_0^2(qR_c)
\left(g^A-g^R\right)
\right],
\label{Pigamma}
\end{equation}
where
\begin{equation}
\mathcal A(q)
=
\frac{\bar g^R}{
\left[
1-\mathcal{J}_0^2(qR_c)\Gamma^2\bar g^R g^A
\right]
\left[
1-\mathcal{J}_0^2(qR_c)\Gamma^2\bar g^R g^R
\right]
}.
\label{eq:A}
\end{equation}

To make the dissipative contribution explicit, we write
\begin{equation}
g^R=g_1+i g_2,
\qquad
\bar g^R=\bar g_1+i\bar g_2.
\end{equation}
Since $g^A-g^R=-2ig_2$, only the imaginary part of
$\mathcal A(q)$ contributes to Eq.~\eqref{Pigamma}:
\begin{equation}
\Re\left[
\mathcal A(q)\mathcal{J}_0^2(qR_c)
\left(g^A-g^R\right)
\right]
=
2g_2\,\Im\mathcal A(q)\,
\mathcal{J}_0^2(qR_c).
\end{equation}
Evaluating $\Im\mathcal A(q)$ gives
\begin{widetext}
\begin{equation}
\mathcal{P}(\bq,\Omega)
=
\frac{\Omega}{{ 4\pi^2}\ell_B^2}
\,
\mathcal{J}_0^2(qR_c)
\frac{
2\bar g_2 g_2
\left[1-\mathcal{J}_0^4(qR_c)\right]
}{
\left[
1+\mathcal{J}_0^4(qR_c)
-2\mathcal{J}_0^2(qR_c)\Gamma^2 g_1\bar g_1
\right]^2
-
4\mathcal{J}_0^4(qR_c)\Gamma^4 g_2^2\bar g_2^2
}.
\label{eq:full_P-strong}
\end{equation}
\end{widetext}
Equation~\eqref{eq:full_P-strong} retains the full $qR_c$ dependence
of the semiclassical Landau-level form factor and will be used below
to evaluate the phonon--electron scattering rate and the thermal
conductivity.

\section{Phonon Thermal conductivity}
\label{thermal-general}
We now turn to the evaluation of the phonon contribution to the
thermal conductivity. In what follows, we will focus on the case when the chemical potential is at the center of the Landau level, where $\kappa_{\rm ph}$ is at minimum.

Performing the angular integration in
Eq.~\eqref{eq:kappa},
we obtain 
\begin{equation}
\kappa_{\rm ph}
=
\frac{v_s^4}{16
\pi T^2}
\int_0^\infty dq\,
\frac{q^3}{\sinh^2(v_s q/2T)}
\frac{1}{\gamma_{\rm tot}(q)},
\label{eq:kappa_ph_2D}
\end{equation}
where the total scattering rate $\gamma_{\rm tot}(q)$, 
given by
Eq.~\eqref{eq:relaxation_time},
includes both the phonon--electron
contribution and the momentum-independent 
scattering by disorder.

Using the dimensionless variables $u=v_s q/T$ and
$a=TR_c/v_s$ introduced in 
Eqs.~\eqref{udefinition} and \eqref{eq:adefinition}, respectively, 
and recalling that $z=qR_c=au$,
 Eq.~\eqref{eq:kappa_ph_2D} becomes 
\begin{equation}
\kappa_{\rm ph}
=
\frac{T^2}{16{\pi}}
\int_0^\infty du\,
\frac{F(u)}{\gamma_{\rm tot}(u)}\equiv\frac{T^2}{16{\pi} T_{\rm BG}}\int^{\infty}_{{0}} I(u)du,
\label{eq:thermalfull}
\end{equation}
where
\begin{equation}\label{eq:F(u)}
I(u)=\frac{T_{\rm BG} F(u)}{\gamma_{\rm tot}(u)},\quad
F(u)=\frac{u^3}{\sinh^2(u/2)}
\end{equation}
is the thermal weight with a maximum at $u\equiv u_T{=}2.58$.

 In the absence of phonon--electron
scattering, the total scattering rate reduces to the
momentum-independent background $\gamma_0=1/\tau_{\rm ph}^0$, and the thermal
weight determines the dominant phonon momenta,
$q\sim u_T T/v_s$. 
In this limit, the phonon thermal
conductivity scales as $\kappa_{\rm ph}\propto T^2$.
Since phonon--electron scattering adds to the total
scattering rate, this background-limited conductivity
is the maximum value attainable within our model.

More generally, the integrand $I(u)$ in
Eq.~\eqref{eq:thermalfull} is controlled by the
competition between the thermal weight $F(u)$
and the inverse scattering rate $1/\gamma_{\rm tot}(u)$.
The latter can strongly modify the momentum range
of phonons contributing to heat transport.
As temperature increases, the thermal weight shifts
toward larger momenta $q$, corresponding to larger
values of $qR_c=au$, where $a$ is defined in Eq.~\eqref{eq:adefinition}. The phonon response can thus
cross over from the diffusive to the ballistic regime,
where the oscillatory structure of the Landau-level
form factor becomes resolved.

\begin{figure*}
    \includegraphics[width=\linewidth]{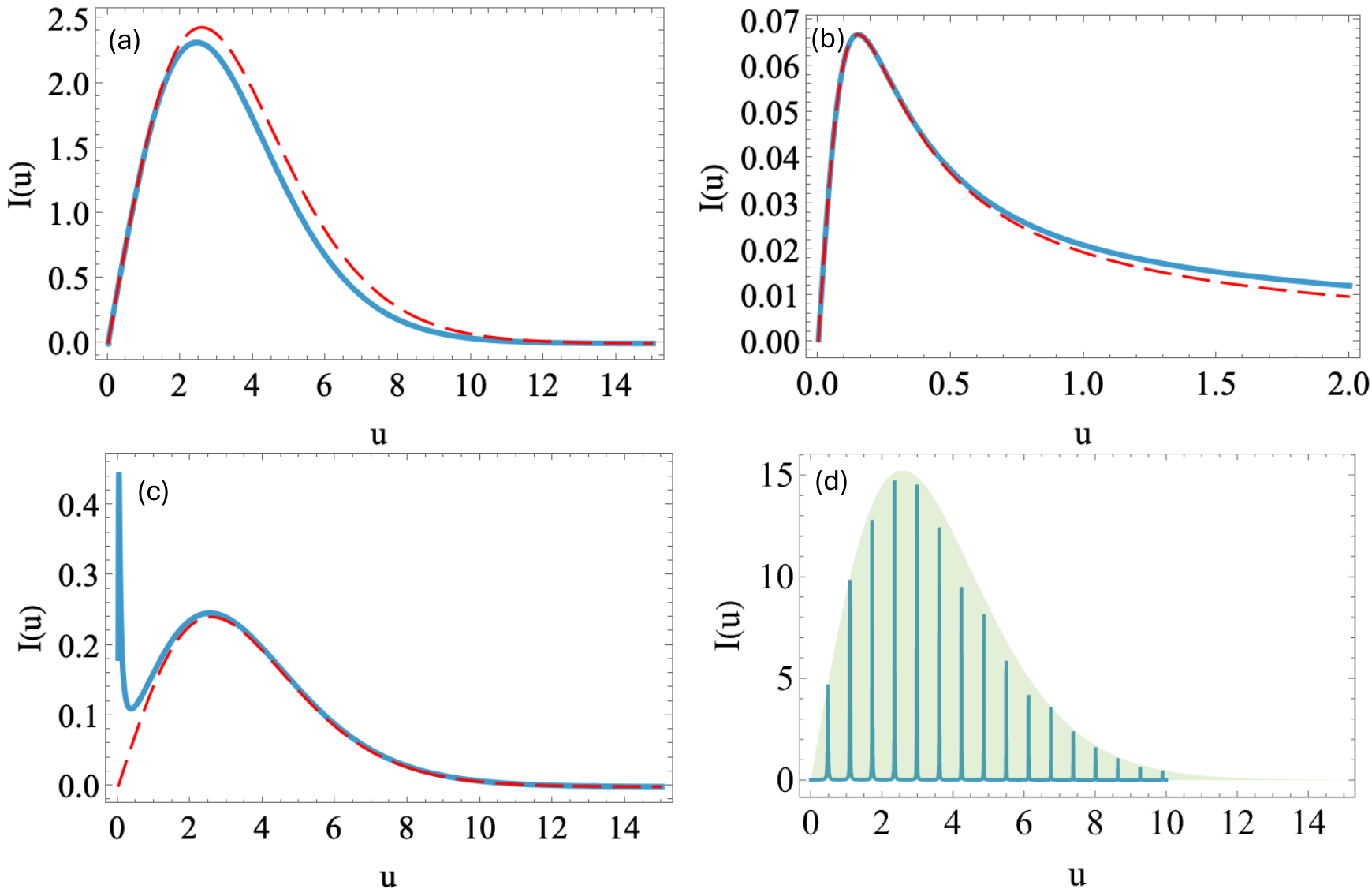}
    \caption{
     Dimensionless integrand $I(u)$ of the phonon thermal 
conductivity, defined in Eq.~\eqref{eq:thermalfull}, 
as a function of the dimensionless phonon momentum 
$u=qv_s/T$ at four representative temperatures.
     The blue curves are obtained by evaluating the 
phonon--electron scattering rate using the full 
polarization function, Eq.~\eqref{eq:full_P-strong1}, 
while the red dashed curves show the corresponding 
limiting forms for comparison.
The temperatures are chosen to illustrate the distinct
asymptotic regimes rather than to represent an 
experimentally accessible temperature range. 
(a) Long-wavelength diffusive regime: $T=10^{-5}$ ($q_T R_c=2.58\times10^{-4}$).
The full result is  well  reproduced
by
the $\gamma_{\rm ph\text{-}el}(\bq)\propto q^2$ approximation   (red dashed
curve).
(b) Intermediate diffusive regime: $T=10^{-3}$ ($q_T R_c=2.58\times10^{-2}$).  The broad structure of the integrand reflects the 
logarithmic behavior of $\kappa_{\rm ph}$,
Eq.~\eqref{eq:kappa_diff_log}.
The boundary-limited result obtained by
retaining only $\gamma_0$ is shown for comparison (red dashed
curve).
(c)   Saturated diffusive regime:
$T=0.01T_{\rm BG}$ ($q_T R_c=0.258$).
The full result follows the saturated-scattering 
asymptote over most of the thermal window, crossing 
over to the unsaturated 
$\gamma_{\rm ph\text{-}el}\propto q^2$ 
regime of
 {Eq.~\eqref{eq:Pelph_diff_dsmall}}.
(d)  Ballistic regime:
$T=0.5$ ($q_T R_c=12.9$). 
Suppression of phonon--electron scattering near the
zeros of $\mathcal{J}_0(qR_c)$ produces a sequence of narrow peaks
within the broad boundary-limited envelope (green shaded area).
 In all four panels, we
use $\nu=2.5$, ${\tau_s}=0.2/T_{\rm BG}$, and
$\gamma_0/\gamma_{\rm eff}=7.96\times10^{-5}$, corresponding to
$d{=}28.2$ and $\epsilon=q_\gamma R_c{=}10^{-3}$.
} 
    \label{fig:4}
\end{figure*}

\subsection{Phonon--electron scattering}\label{sec:ph-el}

We now examine how the momentum-dependent phonon--electron scattering
rate modifies the background behavior discussed above. Recall that the parameter $a=TR_c/v_s$ controls
whether the thermally excited phonons probe the
diffusive or ballistic electronic response.
Since $R_c\propto B^{-1}$, the crossover between
these regimes can be driven by varying either $T$
or $B$. In this subsection, we focus on the
temperature dependence at fixed magnetic field.

To analyze the different regimes, it is convenient to rewrite the full polarization
function,  
Eq.~\eqref{eq:full_P-strong}, singling out  {the} oscillatory part:
\begin{equation}
\mathcal{P}(\bq,\Omega)
=
\frac{\Omega}{{ 4\pi^2}\ell_B^2}
\,
\mathcal{J}_0^2(z)\,
\mathcal{R}(z,\Omega),
\label{eq:full_P-strong1}
\end{equation}
where
\begin{equation}
\mathcal{R}(z,\Omega)
=
\frac{
2\bar g_2 g_2\left[1-\mathcal{J}_0^4(z)\right]
}{
\left[
1+\mathcal{J}_0^4(z)
-2\mathcal{J}_0^2(z)\Gamma^2 g_1\bar g_1
\right]^2
-
4\mathcal{J}_0^4(z)\Gamma^4 g_2^2\bar g_2^2
}
\label{Rz}
\end{equation}
is smooth and finite in the vicinity of the Bessel zeros. The evolution of
$I(u)$ across these regimes 
is illustrated in Fig.~\ref{fig:4}.
This form of Eq.~\eqref{eq:full_P-strong} makes explicit the factor
$\mathcal J_0^2(z)$ responsible for the zeros of the polarization function, and hence of the phonon--electron scattering rate,
whenever
\begin{equation}\label{eq:nzero}
\mathcal{J}_0(z_n)=0,
\,
z_1=2.4048,\,
z_2=5.5201,\,
z_3=8.6537,\ldots .
\end{equation}
Since $z=au$, 
the $n^{\rm th}$ Bessel zero corresponds to $u_n=z_n/a$
in the thermal-conductivity integral.
Thus, the parameter $a$
controls the position of the Bessel zeros relative to
the thermal window $u=O(1)$.
As the temperature increases, the zeros
move through this window, leading to three qualitatively distinct
regimes.

For $a\ll1$, the thermally relevant phonons satisfy $qR_c\ll1$ and
probe the diffusive electronic response.  In
this regime, the phonon--electron scattering rate is governed by the
diffusion pole derived in Eq.~\eqref{Pdiff}. The zeros of the
Landau-level form factor occur at $qR_c=O(1)$ and therefore lie far
outside the thermal window.

As $a$ approaches unity, the thermal phonons begin to probe the region
$qR_c=O(1)$ and the first Bessel zeros of the Landau-level form factor enter the thermal window.
The strong suppression of
$\gamma_{\rm ph\text{-}el}(q)$ near these zeros 
substantially
enhances the phonon thermal conductivity.

Finally, for $a\gg1$, the thermally relevant phonons probe the
ballistic regime $qR_c\gg1$, and many zeros of
$\mathcal{J}_0(qR_c)$ lie within the thermal window. In this regime,
the thermal conductivity receives contributions from a sequence of
narrow regions around the Bessel zeros.

At low temperature,
the integrand is smooth and controlled by the diffusive electronic
response. With increasing temperature, the thermal window first
samples the crossover within the diffusive regime and eventually
reaches the zeros of the Landau-level form factor. In the ballistic
regime, these zeros appear as a sequence of sharp peaks in the
integrand, reflecting the strong suppression of phonon--electron
scattering near $\mathcal{J}_0(qR_c)=0$.

\subsubsection{Diffusive limit}\label{subsubsec:dif}

We first consider the low-temperature and strong-field regime $a\ll1$, where the
thermal
phonons 
with momenta satisfying $qR_c=au\ll1$ 
probe
the diffusive electronic response. 
In this regime, the polarization function is given by
Eq.~\eqref{Pdiff}. Evaluating it on the phonon mass shell, $\Omega=v_s q$, we obtain the phonon--electron scattering
rate
\begin{equation}
\gamma_{\rm ph\text{-}el}(q)
=
\frac{g_{\rm ph\text{-}el}^{\,2}D_N}
{ \pi^2\ell_B^2\Gamma v_s}
\frac{q^2}
{1+\left(D_Nq/v_s\right)^2},
\label{eq:Pelph_diff}
\end{equation}
where $D_N$ is given by Eq.~\eqref{DN}.

It is 
convenient
to express this result in terms of the dimensionless
momentum $qR_c$,
\begin{equation}
\gamma_{\rm ph\text{-}el}(q)
=
\gamma_{\rm eff}
\frac{(qR_c)^2}
{1+d^2(qR_c)^2},
\label{eq:Pelph_diff_dimless}
\end{equation}
where 
\begin{equation}
\gamma_{\rm eff}=
\frac{g_{\rm ph\text{-}el}^{\,2}D_N}
{{ \pi^2}\ell_B^2\Gamma v_sR_c^2}
=
\frac{g_{\rm ph\text{-}el}^{\,2}}
{{\pi^2}\ell_B^2v_s}
\propto B,\; 
d=\frac{D_N}{v_sR_c}{\propto B^{-1/2}}.
\label{eq:gammae_d}
\end{equation}
Here $\gamma_{\rm eff}$ sets the characteristic scale of the field-dependent
phonon--electron scattering rate, whereas $d$, defined in Eq.~\eqref{eq:d-difinition}, controls its momentum
dependence.

Although $qR_c\ll1$ throughout the diffusive regime, the second
dimensionless parameter $d$ is not necessarily small. Its physical
meaning
becomes clear 
upon projection onto the phonon mass shell, where
\begin{equation}
\frac{D_Nq^2}{\Omega_{\bq}}=d\,qR_c.
\end{equation}
Thus, the product $d\,qR_c$ compares the inverse electronic diffusion 
time with the phonon
frequency.
For $d\ll1$, this 
product remains small throughout the diffusive regime:
phonons oscillate 
faster than electronic diffusion can relax the
density modulation, and $\gamma_{\rm ph\text{-}el}(q)\propto q^2$.
For $d\gg1$, electronic diffusion catches up with the phonon already
at $qR_c\sim1/d\ll1$. 
For $d q R_c\gg 1$, 
$\gamma_{\rm ph\text{-}el}(q)$ saturates at a $q$-independent value.
We therefore consider these two cases separately.

For $d\ll1$, the denominator in
Eq.~\eqref{eq:Pelph_diff_dimless} can be neglected throughout the
diffusive range $qR_c\ll1$, giving
\begin{equation}
\gamma_{\rm ph\text{-}el}(q)
{=} \gamma_{\rm eff}(qR_c)^2.
\label{eq:Pelph_diff_dsmall}
\end{equation}
If $\gamma_0\gg\gamma_{\rm eff}$, boundary scattering dominates
throughout the diffusive regime,
and $\kappa_{\rm ph}$ retains the boundary-limited $T^2$
behavior: 
\begin{equation}
    \kappa_{\rm ph}^0=\frac{
    v_s^4}{16\pi\gamma_0T^2}\int^\infty_0 \frac{dq \,q^3}{\sinh^2{\frac{v_sq}{2T}}}={\frac{3\zeta(3)}{2\pi} \frac{T^2}{\gamma_0}}.
    \label{eq:boundary}
\end{equation}
The leading field-dependent correction is
\begin{equation}
\Delta\kappa_{\rm ph}
=
-\frac{{v_s^4}\gamma_{\rm eff}}
{{ 16\pi}\gamma_0^2T^2}
\int_0^\infty
\frac{dq\,q^3(qR_c)^2}
{\sinh^2(v_sq/2T)}.
    \label{eq:boundary correction}
\end{equation}
 Recalling that $u=v_sq/T$, 
$\gamma_{\rm eff}\propto B$ and $R_c\propto B^{-1}$,
the correction scales as $\Delta\kappa_{\rm ph}\propto -T^4/B$.

A more interesting behavior arises when $\gamma_0\ll\gamma_{\rm eff}$. 
In this case, the thermal conductivity is controlled by the relation between two characteristic momenta,
\begin{equation}
q_T
=\frac{T}{v_s}
\quad
{\rm and}
\quad
q_\gamma=
\frac{1}{R_c}\sqrt{\frac{\gamma_0}{\gamma_{\rm eff}}},
\end{equation}
where $q_T$ is the
thermal momentum and $q_\gamma$ is
defined by $\gamma_{\rm ph\text{-}el}(q_\gamma)\sim \gamma_0$.

For $q_T\ll q_\gamma$, the thermally excited phonons predominantly
sample the region where $\gamma_{\rm ph\text{-}el}(q)\ll \gamma_0$, and the conductivity remains
boundary limited, $\kappa_{\rm ph}\propto T^2$.

A qualitatively different behavior emerges when
\begin{equation}
q_\gamma\ll q_T\ll R_c^{-1}.
\label{eq:diff_log_window}
\end{equation}
In this regime, boundary scattering still dominates at the smallest
momenta, $q\lesssim q_\gamma$, but phonon--electron scattering
dominates over the broad interval
$q_\gamma\lesssim q\lesssim q_T$. Since $q\ll q_T$ in most of this
interval,
\begin{equation}
\sinh^{-2}\left(\frac{v_sq}{2T}\right)
\simeq
\left(\frac{2T}{v_sq}\right)^2.
\end{equation}
Using this approximation and $\gamma_{\rm ph\text{-}el}(q){=}\gamma_{\rm eff}(qR_c)^2$, 
the leading logarithmic
contribution to the thermal conductivity
becomes
 \begin{align}
\kappa_{\rm ph}
&{=}
\frac{v_s^4}{16\pi T^2}
\int_{q_\gamma}^{q_T}dq\,
\frac{q^3}{\gamma_{\rm eff}(qR_c)^2}
\left(\frac{2T}{v_sq}\right)^2
\nonumber\\
&=
\frac{v_s^2}{4\pi\gamma_{\rm eff} R_c^2}
\int_{q_\gamma}^{q_T}\frac{dq}{q}
=
\frac{v_s^2}{4\pi\gamma_{\rm eff} R_c^2}
\ln\left(\frac{q_T}{q_\gamma}\right)\nonumber\\
&\propto B\ln\left(\frac{T}{\sqrt{L}}\right).
\label{eq:kappa_diff_log}
\end{align}
 The logarithmic dependencies on $T$ and $L$ originate
from the broad
momentum interval in which phonon--electron scattering
dominates over boundary scattering while retaining its
$q^2$ dependence.

\begin{figure}
    \centering
    \includegraphics[width=\linewidth]{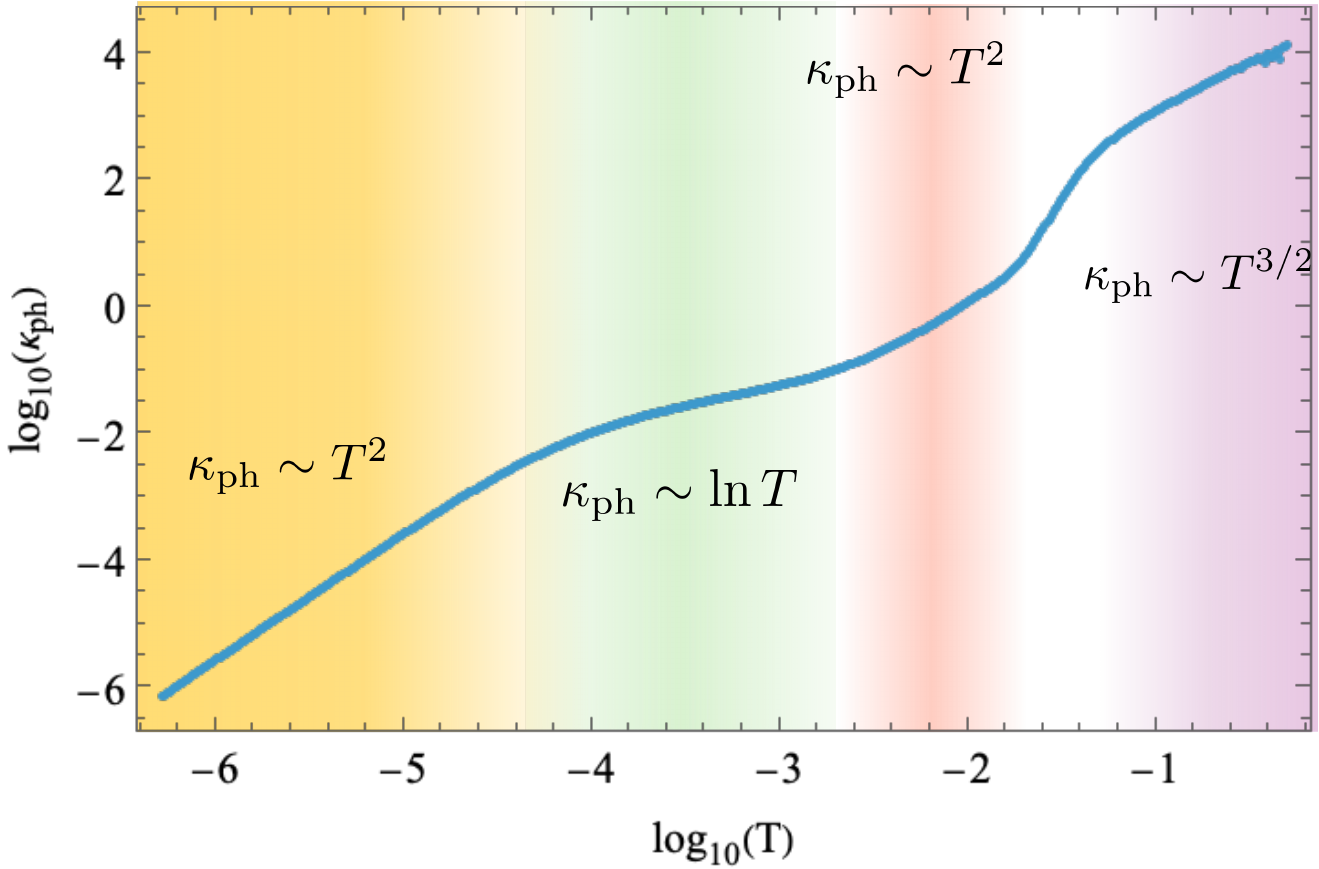}
    \caption{
    Illustration of a possible temperature dependence of the
phonon thermal conductivity $\kappa_{\rm ph}$ (in units of $T_{BG}$) across the
diffusive and ballistic regimes, for weak boundary
scattering ($\epsilon\ll 1$)  and $d\gg1$. With increasing temperature, $\kappa_{\rm ph}$ evolves
from the boundary-limited $T^2$ behavior through an
intermediate logarithmic regime to a second $T^2$
regime associated with saturation of the diffusive
phonon--electron scattering rate calculated numerically using Eq.~\ref{eq:kappa_ph_2D}. At higher temperatures,
the ballistic electronic response becomes important,
leading to a crossover to the $T^{3/2}$ behavior.
The shaded regions indicate the corresponding asymptotic
regimes. The numerical results are obtained for
$\nu=2.5$, ${\tau_s}=0.2/T_{\rm BG}$, and
$\gamma_0/\gamma_{\rm eff}=7.96\times10^{-5}$, corresponding to
$d=28.2$ and $\epsilon=q_\gamma R_c{=} {8.92}\times 10^{-3}$.     } \label{fig:5}
\end{figure}

For $d\gg1$, an additional momentum scale,
$q
\sim1 /dR_c$, appears already within the diffusive regime. The resulting
behavior is controlled by the relative magnitude of
\begin{equation}
\epsilon=\sqrt{\frac{\gamma_0}{\gamma_{\rm eff}}}
=q_\gamma R_c\label{epsdiff}
\end{equation}
and $1/d$.

We first consider $\epsilon\ll1/d$,  for which
three distinct regimes emerge within the diffusive limit.
As temperature increases, the system initially follows
the same behavior as in the $d\ll1$ case, evolving from
the boundary-limited $T^2$ regime at $q_TR_c\ll\epsilon$
to the intermediate logarithmic regime at
$\epsilon\ll q_TR_c\ll1/d$
[Fig.~\ref{fig:4}(a)--(b)].
Upon further increasing the temperature, such that
$1/d\ll q_TR_c\ll1$, the thermally relevant phonons
probe the regime in which
the
phonon--electron scattering rate saturates at a 
momentum-independent value,
\begin{equation}
\gamma_{\rm ph\text{-}el}(q)
=
\gamma_{\rm eff}
\frac{(qR_c)^2}{1+d^2(qR_c)^2}
=
\frac{\gamma_{\rm eff}}{d^2}.
\label{eq:T^2 high T}
\end{equation}
Consequently,
\begin{equation}
\kappa_{\rm ph}
\propto
\frac{T^2}
{\gamma_{\rm eff}(\epsilon^2+d^{-2})}.
\end{equation}
Since $\epsilon\ll1/d$, the  phonon--electron 
scattering 
dominates over boundary scattering in this regime,
giving [Fig.~\ref{fig:4} (c)]
\begin{equation}
\kappa_{\rm ph}
\propto
\frac{T^2
d^2
}{\gamma_{\rm eff}}{\propto\frac{T^2}{B^2}}.
\label{eq:electron T^2}
\end{equation}

Thus, within the diffusive regime, increasing temperature produces
the sequence
\begin{equation}
T^2
\longrightarrow
\ln T
\;\longrightarrow\;
T^2.
\end{equation}

These three regimes are visible in the low-temperature part of
Fig.~\ref{fig:5}. Although the first and third regimes
have the same $T^2$ dependence, they have different physical origins:
the low-temperature regime is limited by the background scattering
$\gamma_0$, whereas the higher-temperature $T^2$ regime results from the
saturation of the phonon--electron scattering rate. The intermediate logarithmic
regime separates these two limits. It occurs when phonon--electron
scattering dominates over boundary scattering over a broad momentum
range, but $\gamma_{\rm ph\text{-}el}(q)$ still grows as $q^2$ and has
not yet reached its saturation value.

For the opposite hierarchy, $\epsilon\gg1/d$, the situation is
qualitatively different. In this case,
$\gamma_0\gg\gamma_{\rm eff}/d^2$, so the phonon--electron scattering rate
saturates before it can exceed the background rate. Boundary
scattering therefore remains dominant throughout the diffusive
regime, and
$\kappa_{\rm ph}\propto T^2$ all the way up to the diffusive--ballistic crossover.

\begin{figure*}
    \centering
\includegraphics[width=\linewidth]{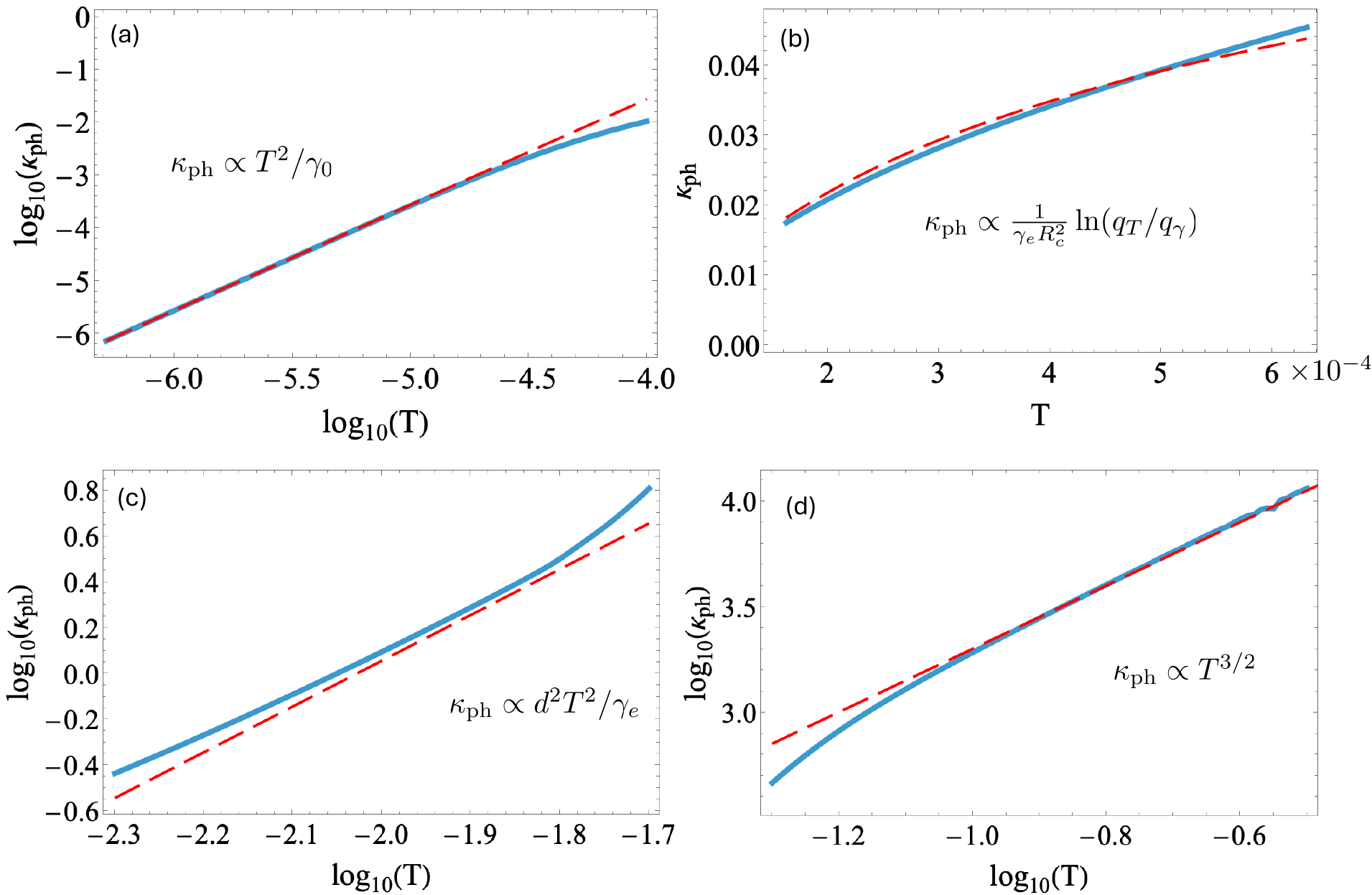}
    \caption{Comparison of the 
    full numerical result for the phonon thermal conductivity
(blue curves) with the corresponding asymptotic
limits
(red dashed curves) in the four temperature regimes discussed in the text.
(a) Boundary-dominated regime:
$\kappa_{\rm ph}\propto T^2/ {\gamma_0}$.
(b) Intermediate diffusive regime,
$q_\gamma\ll q_T\ll R_c^{-1}$, 
$\kappa_{\rm ph}\propto
({\gamma_{\rm eff}}R_c^2)^{-1}\ln(q_T/q_\gamma)$.
(c) Saturated diffusive regime:
$\kappa_{\rm ph}\propto d^2T^2/\gamma_{\rm eff}$.
(d) Many-zero ballistic regime:
$\kappa_{\rm ph}\propto T^{3/2}$.
We use $\nu=2.5$, $\tau_s=0.2/T_{\rm BG}$,  {$\gamma_0/\gamma_{\rm eff}=7.96\times10^{-5}$}. Temperatures and the thermal conductivity $\kappa_{\rm ph}$ are expressed in units of
$T_{\rm BG}$.
}
  \label{fig:6}
\end{figure*}

\subsubsection{Ballistic limit}\label{subsubsec:multiple}

We now turn to higher temperatures and weaker fields, where 
thermal phonons 
with larger values of $qR_c$ 
begin to resolve the
momentum dependence of the Landau-level form factor. 
In this regime, the zeros of the phonon-electron scattering rate,
which  lie outside the thermal window in the diffusive regime,
become relevant to the thermal conductivity.

According to Eq.~\eqref{eq:full_P-strong1}, the zeros 
of the phonon--electron scattering rate coincide with 
zeros of the Bessel function $\mathcal{J}_0(qR_c)$.
The $n^{\rm th}$ zero, $z_n$, defined in 
Eq.~\eqref{eq:nzero}, occurs at $u_n=z_n/a$ in the 
thermal-conductivity integral.
 For $a\ll1$, even the first zero ($z_1=2.4048$)
lies at $u_1\gg1$, in the exponentially suppressed 
tail of the thermal weight, and thus gives a 
negligible contribution to $\kappa_{\rm ph}$.
As $a$ increases with temperature,
the first zero moves into the thermal window 
$u=O(1)$, where the suppression of phonon--electron 
scattering near the form-factor zero enhances 
the phonon thermal conductivity.

Upon further increasing the temperature 
so that $a\gg1$, 
multiple Bessel zeros
enter the thermal window. Their individual contributions then form a
sequence of narrow peaks in the thermal-conductivity integrand, as
shown in Fig.~\ref{fig:4}(d). We first evaluate the
contribution from a single zero and then sum 
the peaks over.

To evaluate the contribution of the $n^{\rm th}$ Bessel zero $u_n$, we 
observe from
Eq.~\eqref{eq:full_P-strong1} that the vanishing of the
phonon--electron scattering rate at $u=u_n$ is controlled by
${\cal J}_0^2(au)$, while the remaining factors are smooth in its
vicinity. We may therefore write
\begin{equation}
\gamma_{\rm ph\text{-}el}(u)
=
\gamma_n\,\mathcal{J}_0^2(au),
\label{eq:Pelph_nearzero}
\end{equation}
where $\gamma_n$ denotes the coefficient of
$\mathcal{J}_0^2(au)$ in the scattering rate,
evaluated at $u=u_n$.
 Expanding the Bessel function about 
the $n^{\rm th}$ zero as
\begin{equation}
\mathcal{J}_0(z)
=
-\mathcal{J}_1(z_n)(z-z_n),
\end{equation}
and using $z-z_n=a(u-u_n)$ gives
\begin{equation}
\gamma_{\rm ph\text{-}el}(u)
=
\gamma_n\mathcal{J}_1^2(z_n)a^2(u-u_n)^2.
\label{eq:Pelph_firstzero}
\end{equation}
Including the background scattering rate,
\begin{equation}
\gamma_{\rm tot}(u)
=
\gamma_0+
\gamma_n\mathcal{J}_1^2(z_n)a^2(u-u_n)^2.
\label{eq:Ptot_firstzero}
\end{equation}
It is convenient to introduce
$\epsilon_n=
\sqrt{\gamma_0/\gamma_n}$, 
which 
quantifies
the strength of background scattering relative to the
smooth phonon--electron scattering scale near the $n^{\rm th}$ zero. This is the ballistic analogue of the parameter $\epsilon$ in the diffusive limit, Eq.~\eqref{epsdiff}.

For $\epsilon_n\ll1$, the suppression of
$\gamma_{\rm ph\text{-}el}(\bq)$ near the zero produces a 
sharp peak in 
the thermal-conductivity integrand around $u=u_n$, with width
\begin{equation}
\Delta u_n
\sim
\frac{\epsilon_n}
{a|\mathcal{J}_1(z_n)|}.
\end{equation}
 We assume that $\Delta u_n$ is small compared
with both the characteristic scale of variation of $F(u)$
and the separation between neighboring zeros.
This allows us to treat each peak independently
and approximate $F(u)\simeq F(u_n)$ within it.
The contribution of the $n$th peak to the thermal
conductivity is then given by
\begin{align}
\delta\kappa_n
&{=}
\frac{T^2}{16\pi}
\frac{F(u_n)}{\gamma_n}
\int_{-\infty}^{\infty}
\frac{du}
{\epsilon_n^2+
a^2\mathcal{J}_1^2(z_n)(u-u_n)^2}
\nonumber\\
&=
\frac{T^2}{ {16 a}}
\frac{F(u_n)}
{|\mathcal{J}_1(z_n)|\gamma_n\epsilon_n}.
\label{eq:kappa_firstzero}
\end{align}

Since
$u_n=z_n/a$ and the large-$n$ zeros are separated by
$z_{n+1}-z_n{=}\pi$, their spacing in the thermal variable is 
\begin{equation}
u_{n+1}-u_n{=}\frac{\pi}{a}\ll1.
\end{equation}
The zeros are therefore dense on the scale over which the thermal
weight $F(u)$ varies. Each zero contributes a narrow peak of the form
derived above, and summing these contributions gives
\begin{equation}
\kappa_{\rm ph}
=\frac{T^2}{{ 16 a}}
\sum_n
\frac{F(u_n)}
{|\mathcal{J}_1(z_n)|\sqrt{\gamma_0\gamma_n}}.
\label{eq:kappa_manyzeros_sum}
\end{equation}
Note that the thermal factor $F(u_n)$ automatically selects the relevant
zeros, so no separate upper-limit cutoff of  {the} sum over $n$ is required.

To evaluate this sum, we note that for large $n$ the Bessel zeros become
approximately equally spaced,
\begin{equation}\label{eq:zn}
z_n=\left(n-\frac{1}{4}\right)\pi{=} \pi n,
\end{equation}
while the slope of $J_0(z)$ 
near these zeros has the asymptotic behavior
\begin{equation}\label{J1z}
\mathcal{J}_1^2(z_n)
=
\frac{2}{\pi z_n}
=
\frac{2}{\pi^2 n}.
\end{equation}
 We  now have
\begin{equation}
\kappa_{\rm ph}
=
T^2
\frac{{ \pi}}
{{16}a\sqrt{2\gamma_0}}
\sum_n
\frac{\sqrt{n}}{\sqrt{\gamma_n}}\,
F\left(\frac{\pi n}{a}\right).
\end{equation}
Since the Bessel zeros are dense on the scale over which $F(u)$
varies, we may replace the sum by an integral. Using
\begin{equation}
u=\frac{\pi n}{a},
\quad
dn=\frac{a}{\pi}\,du,
\end{equation}
we obtain
\begin{equation}
\kappa_{\rm ph}
=
\frac{T^2}{{ 16}}
\sqrt{\frac{a}{{2\pi}\gamma_0}}
\int_0^\infty du\,
\frac{\sqrt{u}}{\sqrt{\gamma(u)}}\,F(u),
\label{eq:kappa_manyzeros_integral}
\end{equation}
where $\gamma(u)$ is the smooth continuation of
$\gamma_n$ from the discrete positions of the Bessel
zeros to a continuous variable $u$.
 At a zero $z_n$, Eq.~\eqref{Rz} reduces to
$\mathcal{R}(z_n,\Omega)=2\bar{g}_2g_2{=}2g_2^2$
for $\Omega\ll\Gamma$. Consequently,
\begin{equation}
\gamma(u)
=
\frac{g_{\rm ph\text{-}el}^{\,2}g_2^2}
{{\pi^2}\ell_B^2v_s}
T^2u^2
{=
\frac{\gamma_{\rm eff} T^2u^2}{\Gamma^2}},
\label{eq:Pstar_manyzeros}
\end{equation}
 where the last equality follows from Eq.~\eqref{eq:gammae_d}
and $g_2=-1/\Gamma$ at the center of the Landau
 level.
Substituting $F(u)$ in Eq.~\eqref{eq:kappa_manyzeros_integral} then yields
\begin{eqnarray}
\kappa_{\rm ph}
&&=
\frac{T^2}{{16}}
\sqrt{\frac{a}{{ 2\pi}\gamma_0}}
\int_0^\infty du\,
\frac{u^{7/2}}
{\sqrt{\gamma(u)}\,\sinh^2(u/2)}\nonumber\\
&=&
\frac{T{ \Gamma}}{{16}}
\sqrt{\frac{a}{{2\pi}\gamma_0\gamma_{\rm eff}}}
\int_0^\infty du\,
\frac{u^{5/2}}{\sinh^2(u/2)}.
\end{eqnarray}
The remaining dimensionless integral is
\begin{equation}
\int_0^\infty du\,
\frac{u^{5/2}}{\sinh^2(u/2)}
=
4\Gamma\left(\frac{7}{2}\right)
\zeta\left(\frac{5}{2}\right)
{=} 17.83.
\end{equation}
Since $a=TR_c/v_s\propto T$ at fixed magnetic field, the many-zero
contribution therefore is
 \begin{equation}
\kappa_{\rm ph}
{=}
\frac{15\zeta(5/2)}{32\sqrt{2}}
\Gamma
\sqrt{\frac{R_c}{v_s\gamma_0\gamma_{\rm eff}}}
T^{3/2}{\propto\frac{L^{1/2} T^{3/2}}{B^{1/2}} }.
\end{equation}
Note the non-analytic dependencies on the temperature and sample width arising from regularization of the poles in the effective scattering time. 

\subsubsection{Numerical results for the phonon conductivity over a broad temperature range.}

Figure~\ref{fig:6} provides a 
comparison
between the 
phonon thermal conductivity, calculated numerically using Eq.~\eqref{eq:kappa_ph_2D}, and the various asymptotic behaviors
derived above. In the diffusive regime,
Figs.~\ref{fig:6}(a)--(c) show, respectively, the
boundary-limited $T^2$, intermediate logarithmic, and
saturated-scattering $T^2$ regimes. In the ballistic regime,
Fig.~\ref{fig:6}(d) shows that the full result
approaches the predicted $\kappa_{\rm zeros}\propto T^{3/2}$
behavior once many Bessel zeros 
are located within the thermal window.

\subsection{Magnetic-field dependence of the phonon thermal conductivity}\label{subsec:kappaph-field}

So far, we have discussed how the thermal phonon conductivity evolves with
temperature at fixed magnetic field and identified the different
temperature regimes of $\kappa_{\rm ph}$.  We now turn to its
magnetic-field dependence, which is central to understanding the
quantum oscillations.

Varying the magnetic field affects the phonon thermal conductivity
through two related but physically distinct mechanisms. First, the
cyclotron radius $R_c=v_F/\omega_c$ changes with field, thereby changing
the ratio of the characteristic phonon wavelength to the 
cyclotron 
radius. This determines whether the thermally relevant phonons
probe the diffusive or ballistic electronic response and, in the latter
case, how many zeros of the Landau-level form factor fall within the
thermal window. Second, changing the field changes the Landau-level
filling, so that the chemical potential moves through successive
disorder-broadened Landau levels. This produces 
quantum oscillations
of the electronic response and, consequently, of the phonon--electron
scattering rate.

It is convenient to describe both effects in terms of the filling
factor $\nu=E_F^0/\omega_c.$
 Indeed, using Eq.~\eqref{eq:zau}, the parameter $a$, which controls the
momentum scale probed by the thermal phonons, can be expressed directly
in terms of $\nu$:
\begin{equation}
a=\frac{TR_c}{v_s}
=\frac{4T}{T_{\rm BG}}\nu .
\label{eq:a_nu}
\end{equation}
Thus, at fixed temperature, varying the magnetic field changes both the
Landau-level filling and the value of $a$ in a correlated way.

In particular, decreasing the magnetic field (increasing $\nu$)
increases $a$. The thermal phonons therefore evolve from probing the
diffusive regime at small $a$, through the regime in which the first
Bessel zero enters the thermal window, and eventually into the
many-zero ballistic regime at large $a$. Superimposed on this smooth
evolution is the oscillatory dependence associated with the passage of
the chemical potential through successive Landau levels. In the
strong-field regime considered here, where the Landau levels remain
well resolved, this oscillatory dependence can be analyzed within the
highest partially filled Landau level.

\begin{figure*}
    \centering
\includegraphics[width=\linewidth]{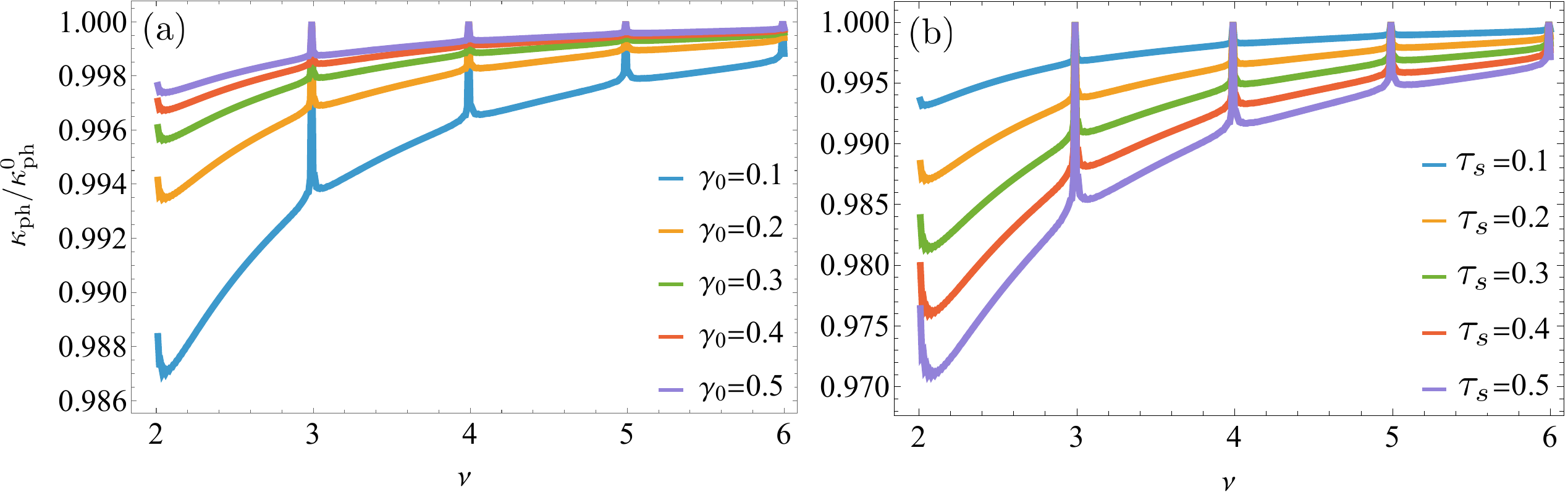}
    \caption{(a) Normalized phonon thermal conductivity
$\kappa_{\rm ph}/\kappa_{\rm ph}^{0}$ as a function of the
Landau-level filling factor $\nu$ for several values of the
background scattering rate $\gamma_0$ in units of $T_{BG}$ at $\tau_s=0.2/T_{BG}$. (b) Normalized phonon thermal conductivity
$\kappa_{\rm ph}/\kappa_{\rm ph}^{0}$ as a function of the
Landau-level filling factor $\nu$ for several values of the electron mean-free time $\tau_s$ in units of $1/T_{BG}$ at $\gamma_0=0.1\,T_{BG}$. The sharp maxima occur near integer
filling, where the chemical potential lies between adjacent Landau
levels and phonon--electron scattering is strongly suppressed.
Increasing $\gamma_0$ reduces the relative amplitude of the oscillations
by masking the modulation of the phonon--electron scattering rate.
We use $T=0.01$ (in units of $T_{BG}$).}
    \label{fig:7}
\end{figure*}
\begin{figure*}

    \includegraphics[width=\linewidth]{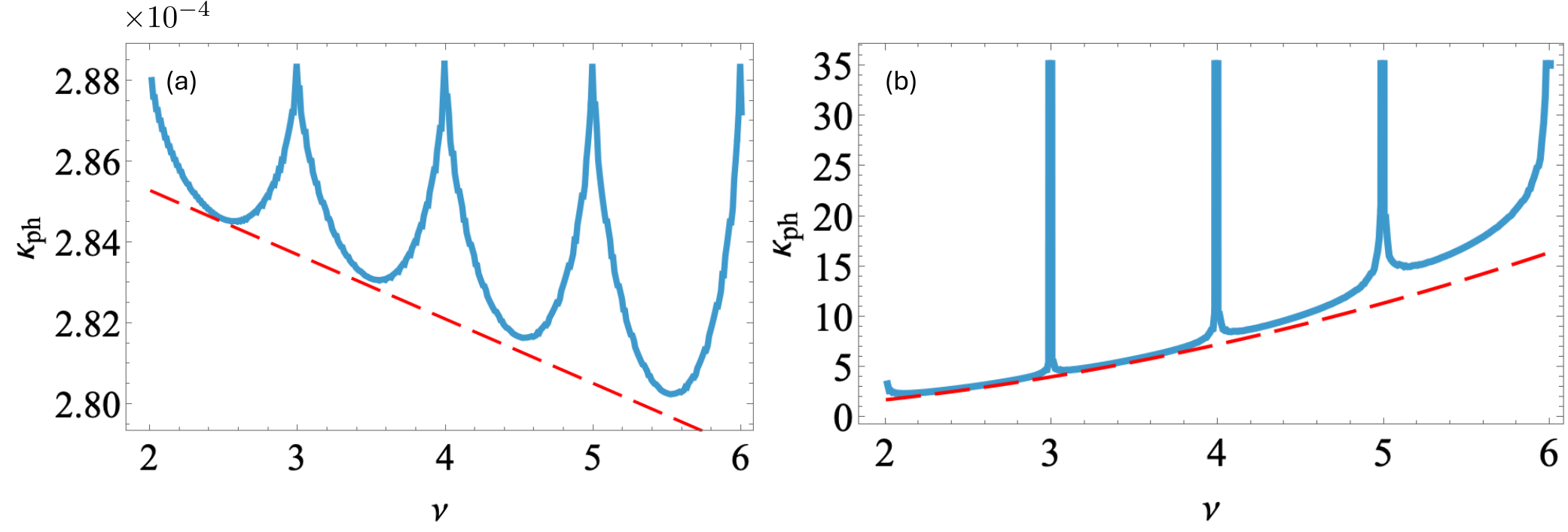}
    \caption{
Phonon thermal conductivity $\kappa_{\rm ph}$ as a function
of filling factor at (a) $T=10^{-5}$, corresponding to
$a=4\times10^{-5}\nu$, and (b) $T=0.01$, corresponding to
$a=0.04\nu$. The blue curves show the full numerical results and the
red dashed curves the corresponding asymptotic expressions. In (a),
the field-dependent correction of
Eq.~\eqref{eq:boundary correction} is added to the boundary-limited
background of Eq.~\eqref{eq:boundary}. In (b), the dashed curve is
given directly by the saturated diffusive result,
Eq.~\eqref{eq:electron T^2}. We use
$\gamma_0=10^{-5}T_{\rm BG}$ and $\tau_s=0.2/T_{\rm BG}$, corresponding to
$d=17.84\sqrt{\nu}>1$ and
$\epsilon=7\times10^{-4}\sqrt{\nu}$, with
$\epsilon d=0.013\nu\ll1$ over the range shown.
Temperatures and the thermal conductivity $\kappa_{\rm ph}$ are expressed in units of
$T_{\rm BG}$.}
    \label{fig:8}
\end{figure*}

We characterize the position of the Fermi energy  within the
highest partially filled Landau level by its fractional filling
$0<\delta\nu<1$. The field-dependent Fermi energy $E_F$ is then
fixed by particle-number conservation,
\begin{equation}
\delta\nu=
\int_{E_N-2\Gamma}^{E_F}d\epsilon\,\rho_N(\epsilon),
\label{eq:filling_condition}
\end{equation}
where $\rho_N(\epsilon)$ is the disorder-broadened density of states
given in Eq.~\eqref{eq:DOS}. Introducing the dimensionless position
of the Fermi energy within the Landau level,
\begin{equation}
x\equiv\frac{E_F-E_N}{2\Gamma},
\qquad -1<x<1,
\end{equation}
Eq.~\eqref{eq:filling_condition} becomes
\begin{equation}
\delta\nu=
\frac{1}{2}
+\frac{1}{\pi}
\left[
\arcsin x+x\sqrt{1-x^2}
\right].
\label{eq:filling_x}
\end{equation}
Thus, $x=0$ corresponds to a half-filled Landau level, while
$x\rightarrow-1$ and $x\rightarrow+1$ correspond to approaching its
lower and upper edges, respectively.

The position of the chemical potential within a Landau level also
affects the diffusive dynamics of the electrons. Repeating the
small-$q$ expansion leading to Eq.~\eqref{Pdiff}, using the
Landau-level form factor in Eq.~\eqref{eq:JNsmallq} together with the
SCBA Green's function in Eq.~\eqref{g<} evaluated at the Fermi energy,
gives
\begin{equation}
D_N(x)
=
D_N\sqrt{1-x^2},
\label{eqDx}
\end{equation}
where $D_N=R_c^2\Gamma$ 
is the diffusion coefficient at half filling.
Thus, electronic diffusion is strongest at the center of the Landau
level, $x=0$, and is progressively suppressed as the chemical
potential approaches either edge, $|x|\to1$.

{ Figure ~\ref{fig:7} shows how the amplitude of the phonon thermal
conductivity oscillations depends on two physically distinct
scattering mechanisms: background phonon scattering [panel (a)]
and elastic electron scattering [panel (b)].
In both cases, the oscillations originate from the modulation
of the phonon--electron scattering rate as the chemical
potential moves through successive disorder-broadened Landau
levels. Near integer filling, the suppression of the electronic
density of states strongly reduces phonon--electron scattering,
allowing $\kappa_{\rm ph}$ to approach its background-limited
value $\kappa_{\rm ph}^{0}$.  Increasing $\gamma_0$, as shown in Fig.~\ref{fig:7}(a), reduces the
relative importance of phonon--electron scattering and thus
suppresses the oscillations of the normalized thermal
conductivity.
}

 Figure~\ref{fig:7}(b) illustrates the effect of electronic disorder
at a fixed background phonon scattering rate.
Increasing $\tau_s$ enhances the oscillation amplitude
by lowering the minima of $\kappa_{\rm ph}/\kappa_{\rm ph}^{0}$,
while leaving the sharp maxima near integer filling
essentially unchanged.
This behavior can be understood from the dependence of the
electronic polarization on the disorder-induced Landau-level
broadening, $\Gamma\propto\tau_s^{-1/2}$.
As follows from Eq.~\ref{Pdiff}, decreasing $\Gamma$
enhances the electronic polarization and hence the
phonon--electron scattering rate within a partially
filled Landau level. This explains why weaker electronic
disorder leads to more pronounced oscillations of the
phonon thermal conductivity.

While the sharp maxima reflect the suppression of phonon--electron
scattering near integer filling, the evolution of the oscillation
minima reveals an additional field dependence of $\kappa_{\rm ph}$.
As illustrated in Fig.~\ref{fig:8}, this dependence is
qualitatively different in the low- and higher-temperature regimes.

At low temperatures, $q_T\ll q_\gamma$, boundary scattering
dominates, and phonon--electron scattering produces only a small
correction to the boundary-limited thermal conductivity.
Eq.~\eqref{eq:boundary correction} therefore gives
\begin{equation}
\Delta\kappa_{\rm ph}
\propto -\gamma_{\rm eff} R_c^2 T^4
\propto -\frac{T^4}{B},
\end{equation}
where we used $\gamma_{\rm eff}\propto B$ and $R_c\propto B^{-1}$.
At fixed temperature, $\Delta\kappa_{\rm ph}\propto-1/B$, so the
negative correction to  $\kappa_{\rm ph}$ becomes weaker with increasing field
and its minima increase toward the
boundary-limited value, as
shown in Fig.~\ref{fig:8}(a).

At higher temperatures, in the saturated diffusive regime
$1/d\ll a\ll1$, phonon--electron scattering dominates over
the background scattering. Equation~\eqref{eq:electron T^2}
therefore gives the leading contribution to the full phonon
thermal conductivity,
\begin{equation}
\kappa_{\rm ph}\propto\frac{d^2T^2}{\gamma_{\rm eff}}
\propto\frac{T^2}{B^2},
\end{equation}
where we used $d\propto B^{-1/2}$ and $\gamma_{\rm eff}\propto B$.
Thus, at fixed temperature, the oscillation minima decrease
with increasing magnetic field, as shown in
Fig.~\ref{fig:8}(b).

The opposite field dependences in the low- and higher-temperature
regimes imply that, at intermediate temperatures, the oscillation
minima can evolve nonmonotonically with magnetic field. As $B$
increases, a minimum can first decrease, reflecting the
phonon--electron-scattering-dominated behavior, and then increase as
the boundary-limited regime is approached.

\section{Application to Bernal Bilayer Graphene}\label{sec:bernal}
We now apply our results to Bernal-stacked bilayer graphene, whose
electronic and phonon properties make it a natural setting for the
physics discussed above. Over a broad range of experimentally
accessible carrier densities, its low-energy electronic dispersion is
approximately parabolic \cite{Koshino2006,Adam2008}, closely matching
the model considered in the preceding sections. In addition, bilayer
graphene exhibits well-resolved Landau quantization and a pronounced
Landau-level structure in electrical and thermoelectric transport
\cite{Wang2010}, while acoustic phonons provide an important
phonon--electron scattering channel \cite{Borysenko2011}. These
properties make bilayer graphene a useful system in which to compare
the conventional electronic contribution to thermal transport with
the oscillatory phonon contribution generated by phonon--electron
scattering.

Our purpose here is not to construct a detailed microscopic model of
bilayer graphene, but rather to use realistic material parameters to
estimate the relative magnitude of these two contributions and to
determine whether a crossover between them can occur at experimentally
relevant temperatures and magnetic fields. Accordingly, we neglect
the detailed sublattice structure of the bilayer wave functions and
approximate the electronic states by the parabolic-band model used
throughout the preceding analysis. We first estimate the relevant
electronic, disorder, and phonon parameters and then use them to
evaluate the total thermal conductivity. We also assume that the bilayer is mounted on a substrate, so that the low-energy out-of-plane phonon modes are quenched while a 
 {large} acoustic impedance  {mismatch at} 
the bilayer/substrate 
 {interface}
prevents substrate phonons from entering the layer. Such conditions are realized, e.g., in monolayer graphene on SiO$_2$ with an electrolytic gate \cite{Efetov:2010}, where the observed $T^4$ scaling of the resistivity below $T_{\rm BG}$ is consistent with electron scattering by 2D acoustic phonons.

\begin{figure*}
    \includegraphics[width=\linewidth]{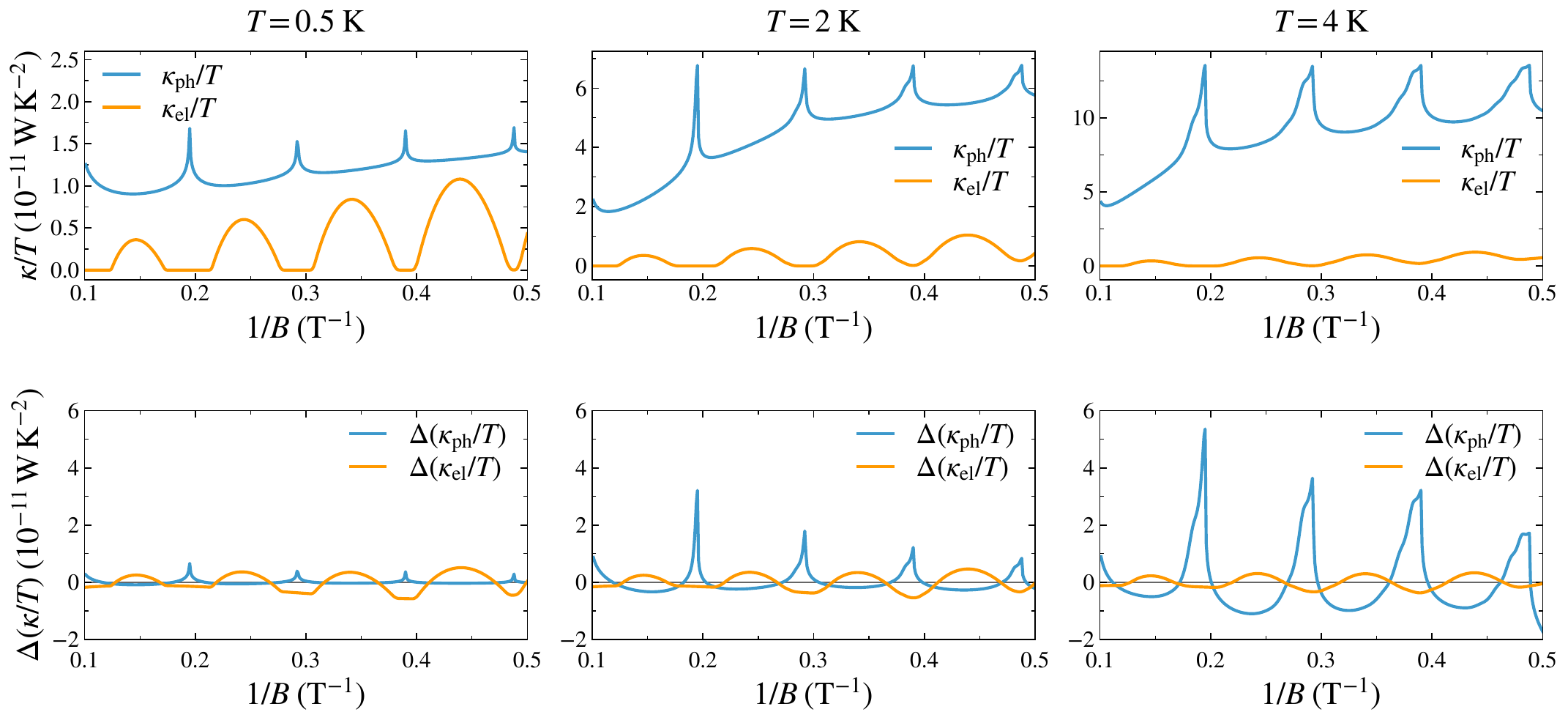}
    \caption{Phonon (blue) and electronic (orange) contributions to the thermal conductivity divided by temperature, $\kappa/T$, as functions of inverse magnetic field $1/B$, for the material parameters of Bernal bilayer graphene, as specified in Sec.~\ref{subsec:paramters}. Elastic scattering of phonons is assumed to be limited by boundaries with an effective mean free path
    %
   $
   L=5\,\mu\mathrm{m}$.
The columns correspond to $T=0.5$, $2$, and $4\,\mathrm{K}$, from left to right.
The top row shows total $\kappa_{\mathrm{ph}}/T$ and $\kappa_{\mathrm{el}}/T$.
The bottom row shows their oscillatory components, $\Delta(\kappa_{\mathrm{ph}}/T)$ and $\Delta(\kappa_{\mathrm{el}}/T)$, obtained by independently subtracting a smooth background from each curve.
Each background is determined by a least-squares fit to a cubic polynomial in $1/B$ over the full displayed field range.
The bottom panels share a common vertical scale to facilitate comparison of the oscillation amplitudes.}
    \label{fig:9}
\end{figure*}

\subsection{Material parameters}\label{subsec:paramters}

We consider a representative carrier density
$n=10^{12}\,{\rm cm}^{-2}$ and use the effective mass
$m^*=0.033m_e$ for Bernal bilayer graphene
\cite{Koshino2006,Adam2008}. At very low energies, the skew interlayer
hopping produces trigonal warping of the otherwise quadratic
dispersion, with a characteristic scale of approximately
$4~{\rm meV}$ \cite{Koshino2006}. The effects of trigonal warping are strongest at very low carrier
densities, while at higher energies the quadratic term dominates.
For the fourfold spin-valley degeneracy of bilayer graphene, the
carrier density is related to the Fermi momentum by
\begin{equation}
n
=
4\frac{\pi k_F^2}{(2\pi)^2}
=
\frac{k_F^2}{\pi}.
\end{equation}
 Thus, for
$n=10^{12}\,{\rm cm}^{-2}$,
\begin{equation}
k_F=\sqrt{\pi n}
=1.77\times10^8~{\rm m}^{-1}.
\end{equation}
Using the parabolic dispersion, we then obtain
\begin{equation}
E_F^0=\frac{\hbar^2k_F^2}{2m^*}=36~{\rm meV},
\quad
v_F=\frac{\hbar k_F}{m^*}=6.2\times10^5~{\rm m/s}.
\end{equation}

To estimate the disorder scale, we use the mobility
$\mu=15000~{\rm cm^2/(V\,s)}$ 
reported in
Ref.~\cite{morozov2008}. For a parabolic band,
the corresponding transport scattering time is
\begin{equation}
\tau_{\rm tr}=\frac{\mu m^*}{e}
=2.8\times10^{-13}~{\rm s}.
\end{equation}
For an 
estimate, we identify the single-particle
elastic scattering time entering our calculation with the transport
time,
 ${\tau_s}{=}\tau_{\rm tr}$. 
The corresponding  zero-field disorder broadening entering our calculation is
therefore
\begin{equation}
\frac{\hbar}{2{\tau_s}}{=}{1.17}~{\rm meV}.
\end{equation}

For the phonon sector, we take the longitudinal sound velocity
$v_s=2.0\times10^4~{\rm m/s}$ \cite{Bandurin2018}. The
deformation-potential coupling to longitudinal acoustic phonons is
parameterized by
\begin{equation}
|g_{\rm ph-el}|^2=\frac{C^2\hbar}{2\rho v_s}.
\end{equation}
Using the acoustic deformation potential $C=15~{\rm eV}$
obtained from first-principles calculations
\cite{Borysenko2011}, together with
$\rho=1.52\times10^{-6}~{\rm kg/m^2}$, gives
\begin{equation}
g_{\rm ph-el}^{\,2}
{=}3.9\times10^{-31}~{\rm eV^2\,m^3}.
\end{equation}
Finally, we estimate the background phonon scattering time from
boundary scattering, $\tau_0\sim L/v_s$. For  example, for a sample
of width
$L=5~\mu{\rm m}$, this gives
\begin{equation}
\tau_0{=}2.5\times10^{-10}~{\rm s}.\label{tau0}
\end{equation}

Although point defects cannot render the phonon thermal conductivity finite by themselves \cite{physkin}, they can affect the temperature dependence of $\kappa_{\rm ph}$ in the presence of boundary scattering \cite{Herring:1954}. However, 
using the Rayleigh scattering rate of 2D phonons by point mass-defects \cite{Klemens:1994}, one can show that this effect becomes important 
only at temperatures of
several tens of Kelvin,
even in a strongly damaged sample with $1\%$ of mass defects.

In the following, we consider temperatures
$T=0.5$--${4}~{\rm K}$  
and magnetic fields $B=2$--$10~{\rm T}$.
For the parameters of Bernal bilayer graphene, the Bloch--Gr\"uneisen temperature is
$T_{\rm BG}{=}54~{\rm K}$, 
so that the temperatures
considered here   lie well within the low-temperature
regime $T\ll T_{\rm BG}$. Over the field range considered, $\omega_c{\tau_s}{=}{3}$--${15}$ 
and $\nu={5.1}$--$1.0$. 
 The strong-field approximation is therefore marginal
at the lower end of this range but becomes progressively
better justified with increasing magnetic field.
The Lifshitz--Kosevich damping factor $R_\kappa$
for the electronic thermal conductivity, derived in
App.~\ref{app:WF}, varies between $0.48$ and $0.9996$
and is retained in the numerical calculations.

The parameter controlling the characteristic phonon momentum relative
to the cyclotron scale is $a=0.038$--$1.52$, corresponding to
$q_T R_c=2.58a=0.098$--$3.93$.
The thermally active phonons therefore
predominantly probe the diffusive electronic response, approaching
the diffusive--ballistic crossover only at the highest temperatures
and lowest fields considered.

Finally, as shown in Appendix~\ref{app:heat bath},
the condition $l_{\rm el}\ll l_{\rm ph}$ is well satisfied
throughout the parameter range considered here, justifying
the treatment of electrons as a thermal bath for phonons.

\subsection{Crossover between electronic and phonon quantum oscillations}\label{subsec:results}

We now use these material parameters to evaluate the
electronic and phonon contributions to the thermal
conductivity.
The phonon contribution, $\kappa_{\rm ph}(B,T)$,
is obtained from Eq.~\eqref{eq:kappa}, incorporating
both phonon--electron and boundary scattering.

To evaluate the electronic thermal conductivity,
we use the energy-resolved electrical conductivity
$\sigma(\varepsilon)$ in the quantizing magnetic field.
Neglecting the thermoelectric correction, we obtain \begin{equation}
\kappa_{\rm el}(B,T)
=
\frac{1}{e^2T}
\int d\varepsilon\,
[-n_{\rm F}'(\varepsilon-E_F)]
(\varepsilon-E_F)^2\sigma(\varepsilon).
\label{eq:electronic_conductivities}
\end{equation}
For well-resolved Landau levels and short-range disorder,
the SCBA yields~\cite{ando1974}
\begin{equation}
\sigma(\varepsilon)
=
4\sum_{N=0}^{\infty}
A_N S\left(\frac{\varepsilon-\varepsilon_N}{2\Gamma}\right),
\label{eq:energy_resolved_sigma}
\end{equation}
where $A_N=(e^2/\pi^2)(N+1/2)$,
$\varepsilon_N=\omega_c(N+1/2)$, and
$S(x)=(1-x^2)\theta(1-|x|)$.
The factor of four accounts for the spin-valley degeneracy
of Bernal bilayer graphene.
The same degeneracy factor enters the electronic
polarization function in Eq.~\eqref{Pidef} and, consequently,
the phonon--electron scattering rate in
Eq.~\eqref{eq:Pelph_general}.
Since the scattering time $\tau_s$ is estimated from
the experimental mobility, no additional degeneracy
factor enters the Landau-level broadening $\Gamma$.
The total thermal conductivity is then given by
\begin{equation}
\kappa_{\rm tot}(B,T)
=
\kappa_{\rm el}(B,T)+\kappa_{\rm ph}(B,T).
\end{equation}

To understand how quantum oscillations of thermal 
conductivity evolve with temperature, it is useful to
first examine the electronic and phonon contributions
separately. Since the electronic and phonon oscillations
have opposite phases, their relative amplitudes determine
both the amplitude and the phase of the total oscillatory
response. Importantly, the dominant contribution to the
thermal conductivity need not be the dominant contribution
to its oscillations. In particular, even when phonons
carry most of the heat, the oscillations of the thermal
conductivity can still be dominated by electrons.

This distinction is illustrated in Fig.~\ref{fig:9},
where we plot individual electronic and phonon contributions to
the thermal conductivity divided by temperature (top
panels) and their respective oscillatory components
(bottom panels) as functions of the inverse magnetic field
at three representative temperatures.

At $T=0.5$ K, phonons already carry a substantial fraction
of the heat, and their contribution exceeds that of electrons
over much of the magnetic-field range. Nevertheless, the
amplitude of the electronic oscillations is considerably
larger than that of the phonon oscillations. 

As the temperature increases to $T=2$ K, the phonon
contribution to the thermal conductivity becomes
substantially larger than the electronic one, while the
amplitudes of their oscillatory components become
comparable over parts of the magnetic-field range.
Since the two contributions oscillate with opposite
phases, one expects a strong suppression of the
oscillations in the total thermal conductivity in
this temperature regime.

Upon further increasing the temperature to $T=4$ K,
the phonons dominate both the thermal conductivity and
its oscillatory component. The quantum oscillations
of the thermal conductivity are now primarily governed
by the modulation of phonon--electron scattering by
Landau quantization rather than by the electronic
contribution to heat transport itself.

\begin{figure}
    \centering
\includegraphics[width=\linewidth]{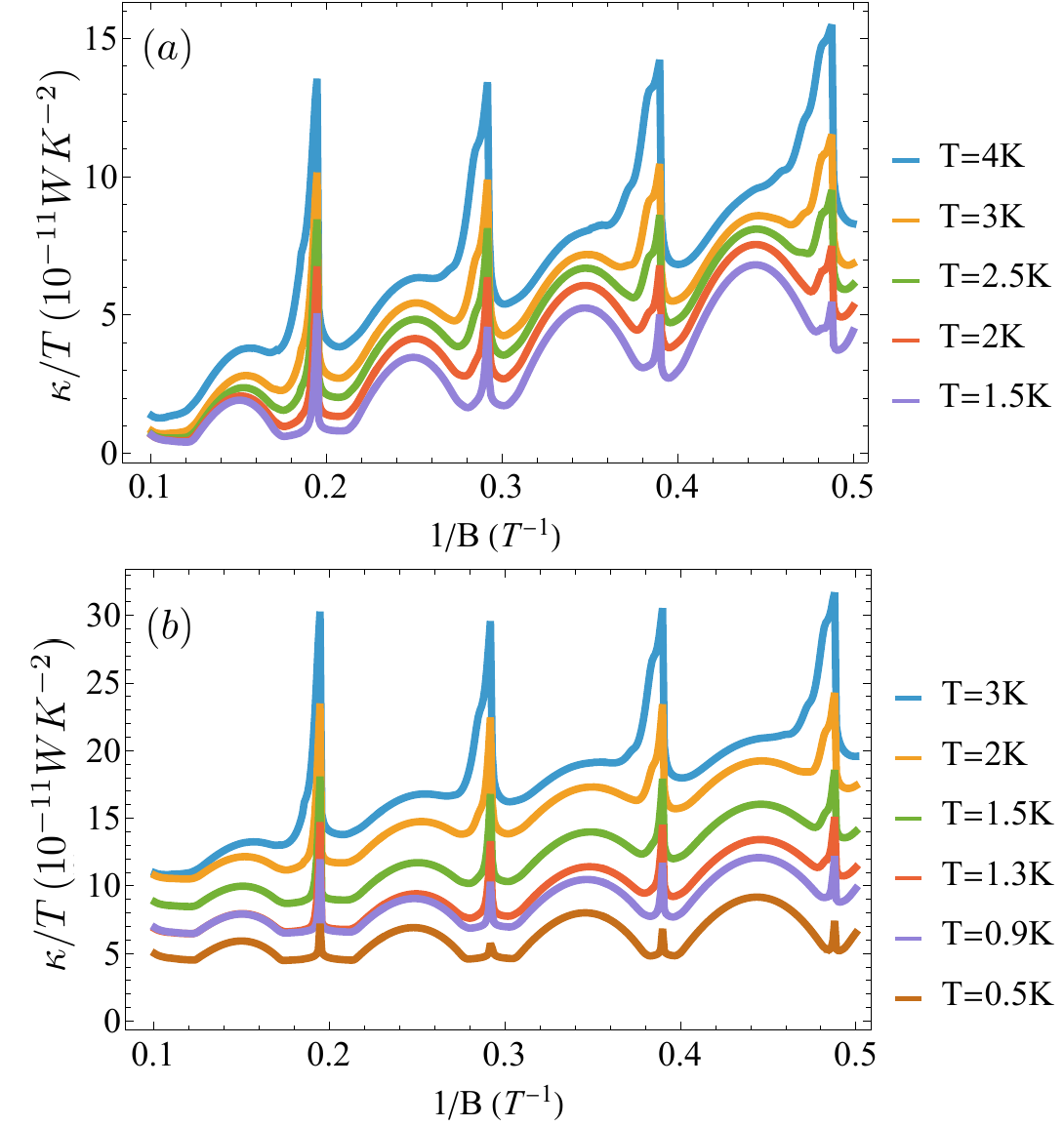}
    \caption{ Total thermal conductivity divided by temperature,
    $\kappa_{\rm tot}/T$ , as a function of inverse magnetic field 
    for 
     {a} range  {of} temperatures  
    and the same material parameters as in Fig.~\ref{fig:9}.
   The boundary-limited mean free paths of phonons are 
   $L=5\,\mu m$ in panel (a) and 
   $L=10\mu m$ in panel (b), which correspond to mean free times of $2.5\times10^{-10}$\,s
   and $5.0\times10^{-10}$\,s, respectively. }
    \label{fig:10}
\end{figure}

 The resulting evolution of the total thermal conductivity
is shown in Fig.~\ref{fig:10}, where we plot
$\kappa_{\rm tot}/T$ as a function of inverse magnetic
field for several temperatures and two sample widths,
$ L=5\,\mu{\rm m}$ and $ L=10\,\mu{\rm m}$.
Recall that the sample 
width controls the phonon
boundary-scattering rate, and
in smaller samples, stronger boundary scattering
can mask the magnetic-field modulation of the phonon
thermal conductivity arising from phonon--electron
scattering.
The vertical dashed lines mark representative magnetic
fields at which the chemical potential lies at the center
of a Landau level, providing a reference for tracking
the phase of the oscillations.

At low temperatures, the oscillations of the total
thermal conductivity exhibit maxima near the centers
of the Landau levels, reflecting their predominantly
electronic origin. As the temperature increases, the
growing phonon oscillations progressively compensate
the electronic ones, leading to a pronounced suppression
of the total oscillation amplitude.
Upon further increasing the temperature, the oscillations
become more pronounced again but with the opposite phase,
exhibiting minima near the centers of the Landau levels.
This phase reversal signals the crossover from
electron-dominated to phonon-dominated quantum
oscillations of the thermal conductivity.

 Another notable feature of Fig.~\ref{fig:10} is the
complex, temperature-dependent line shape of the total
thermal conductivity, reflecting the superposition of
electronic and phonon contributions with markedly different
backgrounds and oscillatory components. Their different
line shapes and field-dependent amplitudes prevent uniform
cancellation across the field range.
A comparison of panels (a) and (b) further reveals
a strong dependence of the crossover temperature on
the sample 
width. For the parameters considered here,
increasing the sample 
{width} from $5$ to $10\,\mu{\rm m}$
shifts the crossover temperature from approximately
$2.5$--$3$ K to $1.3$--$1.5$ K.
This sample-width
 dependence provides an additional
experimental signature of the phonon contribution to
quantum oscillations of the thermal conductivity.

\section{Conclusions}\label{sec:conclusion}

In this work, we developed a microscopic theory of the phonon contribution to thermal transport in a Landau-quantized electron system in the strong-field regime of well-resolved Landau levels. Although the role of Landau quantization in modulating phonon--electron scattering has been discussed previously, its consequences for phonon thermal transport have remained only partially understood. Our analysis shows
that this mechanism gives rise to a rich sequence of transport regimes,
controlled by the interplay of thermal phonon momentum, cyclotron
motion, and disorder-induced electronic diffusion.

Starting from the disorder-averaged electronic polarization function, we determined the phonon self-energy and the resulting phonon--electron scattering rate, which we then used to calculate the phonon thermal
conductivity. The dimensionless parameter $qR_c$ provides a natural
way to characterize how thermal phonons probe qualitatively different
regimes of the Landau-quantized electron dynamics. For $qR_c\ll1$,
phonons probe diffusive electronic dynamics, whereas with increasing
$qR_c$ they begin to resolve the cyclotron motion, leading to a
crossover to the ballistic regime. 

Importantly, the diffusive regime itself contains several distinct
transport regimes. Depending on the relative magnitude of the
boundary-scattering, electron--phonon-scattering, and electronic-diffusion
scales, the phonon thermal conductivity $\kappa_{\rm ph}$ can exhibit,
with increasing temperature, a sequence from the boundary-limited
$T^2$ behavior to an intermediate logarithmic dependence and back to
$T^2$ behavior associated with the saturation of the electron--phonon
scattering rate.

At higher temperatures, the characteristic momentum of thermal
phonons increases, allowing them to resolve the cyclotron motion
of the electrons. In this regime, the momentum dependence of the
Landau-level form factor becomes essential, and the phonon--electron
scattering rate acquires the characteristic factor $J_0^2(qR_c)$.
Near the zeros of $J_0(qR_c)$, phonon--electron scattering is strongly
suppressed, opening narrow momentum windows in which phonon
transport is limited predominantly by boundary scattering.
As the thermal phonon window shifts to larger $qR_c$ with
increasing temperature, it first encounters individual Bessel
zeros and eventually encompasses many of them.
The phonon thermal conductivity thus crosses over from a regime
controlled by the smooth background scattering to one dominated
by these weak-scattering windows. When many such windows contribute
to heat transport, their combined contribution gives rise to
a characteristic $\kappa_{\rm ph}\propto T^{3/2}$ dependence.

 Finally, we applied our results to Bernal bilayer
graphene, using realistic electronic, disorder, and
phonon parameters. We find that the crossover from
electron-dominated to phonon-dominated quantum
oscillations of the thermal conductivity can occur
at experimentally accessible temperatures and
magnetic fields. Importantly, the dominant contribution
to heat transport need not be the dominant contribution
to its oscillations: even when phonons carry most of
the heat, the oscillations can still be dominated by
electrons. With increasing temperature, the competition
between the two out-of-phase contributions leads to
a suppression of the total oscillation amplitude,
followed by a reversal of the oscillation phase.

We further demonstrate that this crossover can be
tuned by varying the sample 
width.
In larger samples,
weaker boundary scattering enhances the effect of
phonon--electron scattering on the thermal conductivity,
shifting the crossover to lower temperatures.
The combined temperature and sample-size dependence
of the oscillations provides a potential experimental
means of identifying their phonon contribution and
distinguishing it from purely electronic effects,
including those associated with the breakdown of
the WF law.

Another natural extension is to three-dimensional systems with
parabolic or Dirac/Weyl electronic spectra. In three dimensions,
Landau levels disperse along the magnetic field, while the phonon
response depends separately on the momentum components parallel and
perpendicular to the field. Still, in the many-Landau-level regime,
the cyclotron radius remains the natural scale separating diffusive
and cyclotron-resolved dynamics. The additional phase space and
modified Landau-level form factors will change the temperature
dependence found here. Such an extension is particularly timely given
the pronounced thermal quantum oscillations observed in three-dimensional
Dirac and Weyl semimetals \cite{Xiang2019,Bermond2025}, including
recent evidence that Landau quantization can strongly modulate
phonon--electron scattering \cite{Bermond2025}.

\acknowledgments
We thank H. Takagi, P. Rei\ss{}, D. Efremov, P. Chandra, A. MacDonald, A. Rastogi, A. Chakraborty, E. K. Kokkinis, V. Dantas Meireles, D. Zverevich, S.-B. Chiu and L. Bonds for fruitful discussions and A. Chernyshev for bringing Ref.~\cite{Herring:1954} to our attention.
 Y.-C.L. and N.B.P. were supported
by the 
 {National Science Foundation grant No}. DMR-2310318. 
Support for this research was provided by the Office of the Vice Chancellor for Research at the University of Wisconsin–Madison with funding from the Wisconsin Alumni Research Foundation (W.-H.K.).
D.L.M. was supported by the National Science Foundation 
grant No.~DMR-2224000.
D.L.M. and N.B.P. are grateful for the hospitality of the Aspen Center for Physics supported by National Science Foundation grant PHY-2210452.

\appendix

\begin{widetext}
\section{Breakdown of the Wiedemann-Franz law in a quantizing magnetic field}\label{app:WF}

In this Appendix, we demonstrate a breakdown of the Wiedemann-Franz (WF) law within the self-consistent Born approximation (SCBA) for 2D electrons in a quantizing magnetic field.

For noninteracting electrons scattered elastically by,
e.g., disorder, the electrical and thermal conductivities
are obtained by thermal averaging of the energy-resolved
conductivity $\sigma(\varepsilon)$ in Eq.~\eqref{eq:energy_resolved_sigma}.
While the electronic thermal conductivity is given by
Eq.~\eqref{eq:electronic_conductivities}, the electrical
conductivity is obtained from
\begin{equation}
\sigma=\int d\varepsilon\,
\left[-n_F'(\varepsilon-E_F)\right]\sigma(\varepsilon).
\label{eq:energy_resolved}
\end{equation}
Both 
Eqs.~
 {\eqref{eq:electronic_conductivities}}
and \eqref{eq:energy_resolved} remain valid in a quantizing magnetic
field~\cite{Oji:1985}.

If $\sigma(\varepsilon)$ varies slowly on the scale of $T$,
the electrical and thermal conductivities obey the Wiedemann--Franz law,
Eq.~\eqref{eq:WF}.
However, Landau quantization leads to a strong variation
of $\sigma(\varepsilon)$ with $\varepsilon$.
To analyze the resulting quantum oscillations, we use
the SCBA expression given in
Eq.~\eqref{eq:energy_resolved_sigma}.
For  {a large number of} 
occupied Landau levels ($N\gg1$), the peak
amplitude can be approximated by a constant $A$ in the
vicinity of the Fermi energy, yielding
\begin{equation}
\sigma(\varepsilon)=
A\sum_{N=0}^\infty
S\left(\frac{\varepsilon-\varepsilon_N}{2\Gamma}\right),
\label{eq:peaks}
\end{equation}
where $A$ includes the degeneracy factor, when applicable.

Applying the Poisson formula,
\begin{equation}
\sum_{n=-\infty}^{\infty}F(n)=\sum_{k=-\infty}^{\infty}\int_{-\infty}^{\infty}dn\,F(n)\,e^{2\pi ikn},
\end{equation}
to the sum in Eq.~\eqref{eq:peaks}, we obtain
\begin{equation}
\sigma(\varepsilon)=\frac{{2}A\Gamma}{\omega_c}\sum_k(-1)^k e^{2\pi ik\varepsilon/\omega_c}
\int du\,S\left(u\right)e^{-i
a_k u},
\end{equation}
where $u=\left[\varepsilon-\omega_c(n+\tfrac12)\right]/{2}\Gamma$ and $a_k={4}\pi k \Gamma/\omega_c$.
The Fourier transform of a single peak is given by 
\begin{equation}
\int_{-1}^{1}du\,(1-u^2)\,e^{-ia_k u}
=\frac{4\left(\sin a_k-a_k\cos a_k\right)}{a_k^3}
.
\end{equation}
For well-resolved Landau levels ($a_k\to 0$), the last expression is reduced to a constant, equal to $4/3.
$
Hence the energy-resolved conductivity is 
 {given}
by
\begin{equation}
\sigma(\varepsilon)=\sigma_0\left[1+2\sum_{k\ge1}
(-)^k
\cos\!\left(\frac{2\pi k\varepsilon}{\omega_c}\right)\right],
\quad
\sigma_0=\frac{8A\Gamma}{3\omega_c}.
\quad
\label{eq:Fourier}
\end{equation}

Now we perform thermal averaging according to
Eqs.~\eqref{eq:energy_resolved} and
\eqref{eq:electronic_conductivities}.
The Lifshitz-Kosevich (LK) thermal damping factor in the charge conductivity is just the Fourier transform of $(-n'_F)$.
With $\xi=\varepsilon-E_F$ 
\begin{equation}
\int d\xi\,[-n'_F(\xi)]\,e^{2i\pi k\xi/\omega_c}=\frac{X_k}{\sinh X_k}\equiv R_\sigma(X_k), \quad X_k=2\pi^2 k \,T/\omega_c.
\end{equation}
However, the LK factor for the thermal conductivity differs from $R_\sigma$ by a factor of $\xi^2$ inside the integral:
\begin{equation}
\int d\xi\,[-n_F'(\xi)]\,\xi^2\,e^{2i\pi k\xi/\omega_c}=
-(\pi T)^2R''_\sigma(X_k).
\end{equation}

Accordingly,
\begin{align}
\sigma&=\sigma_0\left[1+2\sum_{k\ge1}(-)^k
R_\sigma(X_k)\cos\phi_k\right],\quad \phi_k=\frac{2\pi kE_F}{\omega_c},\\
\frac{\kappa_{\rm el}}{L_0T}&=\sigma_0\left[1+2\sum_{k\ge1}(-)^k
R_\kappa(X_k)
\cos\phi_k\right]
\end{align}
where
\begin{align}
R_\kappa(X_k)&=-3R''_\sigma(X_k)=-3\frac{X_k(1+\cosh^2X_k)-\sinh(2X_k)}{\sinh^3X_k}.
\end{align}
Note that  {the} LK factor in $\kappa_{\rm el}$
is the same as in the oscillatory part of the specific heat \cite{Riggs2011}. The second-order derivative in $R_\kappa$ is implicit already in the earlier result of Ref.~\cite{Andreev1961}.

The LK factors in $\sigma$ and $\kappa_{\rm el}$ coincide only in the limit of $T\to 0$, when
$ R_\kappa(X)\approx R_\sigma(X)\approx 1.$
For $T\gg \omega_c$, they are of opposite signs
\begin{equation}
R_\sigma(X_k)\approx 2X_k e^{-X_k}>0,\quad R_\kappa(X_k)\approx -6(X_k-2) e^{-X_k}<0.
\end{equation}
\begin{figure}
    \centering
    \includegraphics[width=0.8\linewidth]{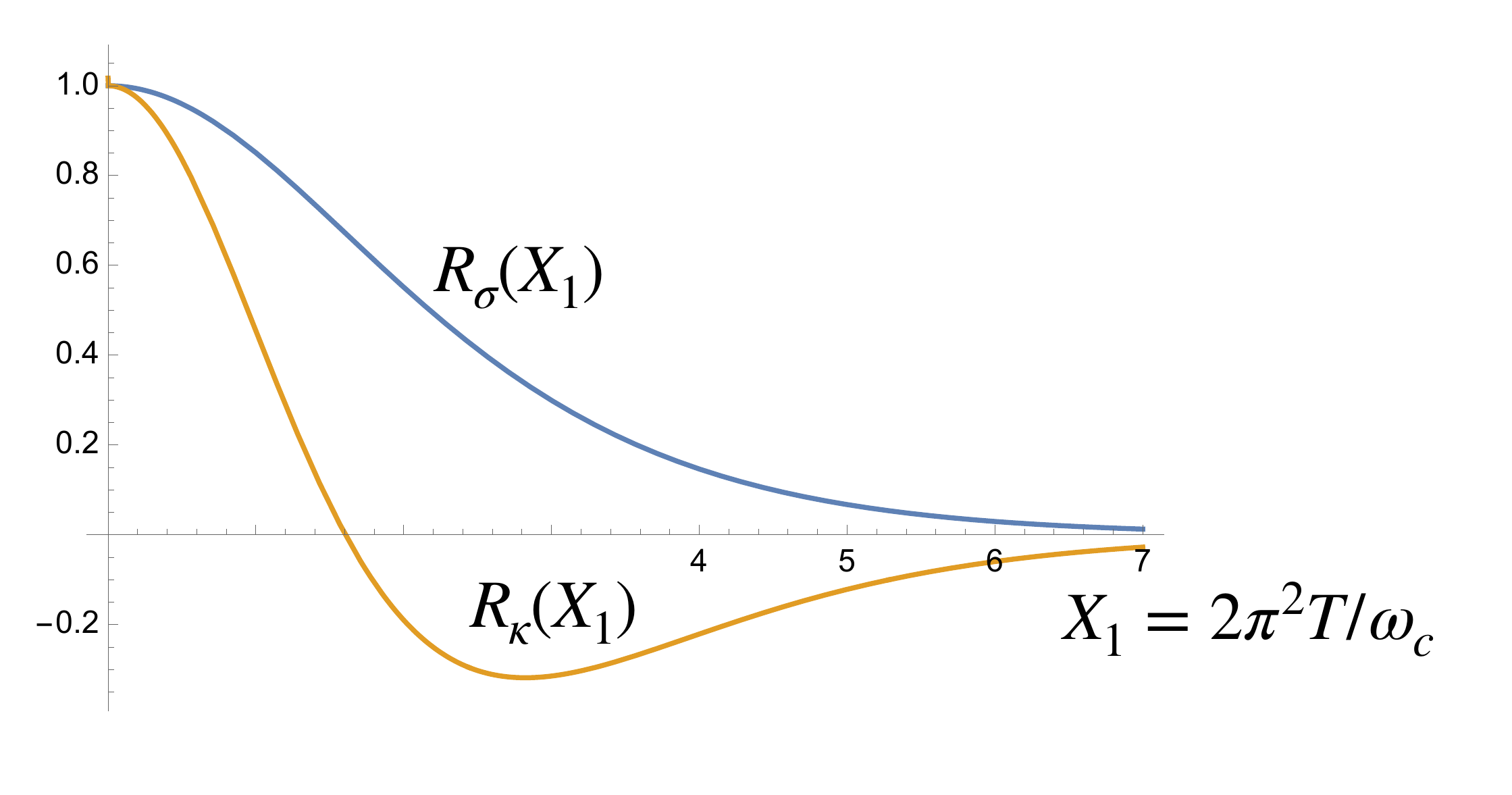}
    \caption{The thermal damping factors for the $k=1$ harmonic in $\sigma$ and $\kappa_{\rm el}$.
    \label{fig:11}}
\end{figure}
The LK factors for the $k=1$ harmonic are plotted in Fig.~\ref{fig:1}. Note that
$R_\kappa(X_1)$ 
vanishes at $T\approx (1.6/2\pi^2)\omega_c\approx 0.08\omega_c$ and remains negative at higher temperatures. In this range, oscillations in the charge and thermal conductivities are out-of-phase.

\section{Imaginary part of the  polarization bubble without vertex corrections, $\mathcal P_0(\bq,\bq',\Omega)$ }
\label{app:B}

In this appendix we derive the 
 imaginary part of the polarization bubble
without vertex corrections, $\mathcal{P}_0^{RA}$, in the Landau-level
representation. For brevity, we refer to it as the
``bare bubble'', even though  it is constructed from
disorder-averaged Green's functions.
Starting from
the general expression, we show that the polarization bubble is diagonal
in momentum space. We then specialize the result to the strong-field,
low-frequency regime considered in the main text.

Substituting the Landau-level expansion of the disorder-averaged
Green's functions, Eq.~\eqref{eq:GFLLexpansion}, into the bare
polarization bubble, Eq.~\eqref{eq:PolBub}, we obtain
\begin{eqnarray}\label{eq:PolBub-1}
\mathcal{P}^{RA}_0(\bq,\bq',\Omega)
&=&
\int_\omega
\int d\br\,d\br'\,
e^{i\bq\cdot\br-i\bq'\cdot\br'}
\sum_n\int\frac{dk_y}{2\pi}\,
e^{ik_y(y-y')}
\chi_n(x-k_y\ell_B^2)
\chi_n^*(x'-k_y\ell_B^2)
g_n^R(\omega+\Omega)
\nonumber\\
&&\times
\sum_{n'}\int\frac{dk_y'}{2\pi}\,
e^{ik_y'(y'-y)}
\chi_{n'}(x'-k_y'\ell_B^2)
\chi_{n'}^*(x-k_y'\ell_B^2)
g_{n'}^A(\omega).
\end{eqnarray}
Here and below, $\int_\omega$ denotes the shorthand introduced in
Eq.~\eqref{eq:A0}, which includes the Fermi-function difference
$\Delta(\omega,\Omega)$.
Explicitly, using $\mathbf{r}=(x,y)$ and $\mathbf{r}'=(x',y')$, we obtain
\begin{eqnarray}
 \mathcal{P}^{RA}_0(\bq,\bq',\Omega)
    &=&\int_\omega
 \sum_{n,n'} \int \frac{d k_y}{2\pi} \int \frac{d k_y'}{2\pi} 
\int dx \int dy \int dx' \int dy'
e^{i q_x x} e^{i q_y y} e^{-i q_x' x'} e^{-i q_y' y'}
\nonumber\\
&&\times e^{i k_y (y - y')} \chi_n(x- k_y \ell_B^2) \chi_n^*(x' - k_y \ell_B^2) g^R_n (
\omega + 
\Omega)
 e^{i k_y' (y' - y)} \chi_{n'}(x' - k_y' \ell_B^2) \chi_{n'}^*(x - k_y' \ell_B^2) g^A_{n'} (
 \omega).\nn\\
 \label{eq:PolBub-2}
\end{eqnarray}
Integrating over $y$ and $y'$ yields:
\begin{eqnarray}\label{eq:int yy'}
\int dy \int dy' e^{i (q_y + k_y - k_y') y} e^{-i (q_y' + k_y - k_y') y'}=
(2\pi)^2 \delta(q_y-q_y' )\delta(q_y' + k_y - k_y'),
\end{eqnarray}
where $ \delta(q_y-q_y' )$ enforces the momentum conservation
condition in the $y$-direction. The prefactor $(2\pi)^2$ then cancels out with those from the integration over $dk_y$ and $dk_y'$. So we get
\begin{eqnarray}\label{eq:PolBub-4}
 \mathcal{P}^{RA}_0(\bq,\bq',\Omega)
    &&=
\delta(q_y-q_y' )\int_\omega
\int d k_y \int dx \int dx' 
e^{i q_x x} e^{-i q_x' x'}
\\\nonumber&&
\times\, \sum_{n,n'}\,\chi_n(x - k_y \ell_B^2) \chi_n^*(x' - k_y \ell_B^2) g^R_n (
\omega + 
\Omega)
 \chi_{n'}(x' - (k_y + q_y) \ell_B^2) \chi_{n'}^*(x - (k_y + q_y) \ell_B^2) g^A_{n'} (
 \omega).
\end{eqnarray}
Defining new integration variables $X = x - k_y \ell_B^2$, $X' = x' - k_y \ell_B^2$, 
the momentum and coordinates integrals become
\begin{eqnarray}
 \int {d k_y} \int dX \, e^{i q_x (X + k_y \ell_B^2)} \chi_n(X) \chi_{n'}^*(X - q_y \ell_B^2)
 \int dX' e^{-i q_x' (X' + k_y \ell_B^2)} 
 \chi_{n'}(X'-q_y\ell_B^2)
\chi_n^*(X')
\end{eqnarray}

Performing the $k_y$ integral yields
\begin{align}
\int dk_y e^{i(q_x - q_x')k_y \ell_B^2} = 2\pi \delta(q_x - q_x') / \ell_B^2,
\end{align}
which, when combined with the result from Eq.~(\ref{eq:int yy'}), enforces full momentum conservation through a factor $\delta(\bq - \bq')$.
Using the definition of the Landau-level form factors, Eq.~(\ref{Jdef}), the remaining integrals over $X$ and $X'$ evaluate to
\begin{eqnarray}\label{eq:PolBub-6}
 \int dX \, e^{i q_x X} \chi_n(X) \chi_{n'}^*(X - q_y \ell_B^2)
\int dX' e^{-i q_x X'} 
 \chi_{n'}(X'-q_y\ell_B^2)
\chi_n^*(X')
=|J_{nn'}(\bq)|^2.
\end{eqnarray}

Substituting this result back into Eq.~(\ref{eq:PolBub-4}), and combining with the delta functions enforcing full momentum conservation, we arrive at a compact expression for the polarization bubble in the strong-field limit:
\begin{eqnarray}\label{eq:PolBub-8}
 \mathcal{P}^{RA}_0(\bq,\bq',\Omega)
    =
 (2\pi)^2\delta(\bq-\bq')
\frac{1}{2\pi\ell_B^2}\int_\omega
\sum_{n,n'} |J_{nn'}(q)|^2 g^R_n (
\omega + 
\Omega) g^A_{n'} (
\omega).
\end{eqnarray}
The factor $\delta(\bq-\bq')$ reflects the translational invariance of
the disorder-averaged response. We therefore define
\begin{equation}
\mathcal{P}^{R\alpha}_0(\bq,\bq',\Omega)
=
 (2\pi)^2\delta(\bq-\bq')\,
\mathcal{P}^{R\alpha}_0(\bq,\Omega),
\qquad \alpha=A,R.
\end{equation}

In the strong-field limit, we project the sum in Eq.~\eqref{eq:PolBub-8} onto the highest partially filled
Landau level, $n=n'=N$. The $RA$ contribution then becomes
\begin{equation}\label{eq:PolBub-9}
\mathcal{P}^{RA}_0(\bq,\Omega)
=
\frac{1}{ 2\pi\ell_B^2}
\int_\omega
|J_N(\bq)|^2
g_N^R(\omega+\Omega)
g_N^A(\omega).
\end{equation}
The corresponding $RR$ contribution is obtained by replacing the
advanced Green's function with a retarded one,
\begin{equation}\label{eq:PolBub-5b}
\mathcal{P}^{RR}_0(\bq,\Omega)
=
\frac{1}{ 2\pi\ell_B^2}
\int_\omega
|J_N(\bq)|^2
g_N^R(\omega+\Omega)
g_N^R(\omega).
\end{equation}
The same momentum-space convention will be used for the full
polarization function.


\section{Evaluation of $\mathcal{P}^{RA/RR}_1(\bq,\bq',\Omega)$}

We now evaluate the first-order vertex correction. Substituting the
Landau-level representation of the four disorder-averaged Green's
functions into the second term of Eq.~\eqref{ladder}, and retaining explicitly
the disorder strength $V_0^2$, we obtain
\begin{align}
\mathcal{P}^{RA}_1(\bq,\bq',\Omega)
&=
 V_0^2\int_\omega
\sum_{n_1,\ldots,n_4}
g^R_{n_1}(\omega+\Omega)
g^R_{n_2}(\omega+\Omega)
g^A_{n_3}(\omega)
g^A_{n_4}(\omega)
\int d\br\,d\br'\,d\br_1
\nonumber\\
&
\frac{1}{(2\pi)^4}
\int dk_1\cdots dk_4\,
e^{i\bq\cdot\br-i\bq'\cdot\br'}
e^{ik_1(y-y_1)}
e^{ik_2(y_1-y')}
e^{ik_3(y'-y_1)}
e^{ik_4(y_1-y)}\nonumber\\
&
\chi_{n_1}(x-k_1\ell_B^2)\chi_{n_1}(x_1-k_1\ell_B^2)
\chi_{n_2}(x_1-k_2\ell_B^2)\chi_{n_2}(x'-k_2\ell_B^2)\nonumber\\&
\chi_{n_3}(x'-k_3{\ell_B^2})\chi_{n_3}(x_1-k_3{\ell_B^2})
\chi_{n_4}(x_1-k_4{\ell_B^2})\chi_{n_4}(x-k_4{\ell_B^2}),
\label{eq:B1}
\end{align}
where  we denote
$k_y$ by $k$. 
The integrations over $y$, $y'$, and $y_1$ give
\begin{equation}
(2\pi)^3
\delta(q_y+k_1-k_4)
\delta(-q_y'-k_2+k_3)
\delta(-k_1+k_2-k_3+k_4),
\end{equation}
which imply
\begin{equation}
k_4=k_1+q_y,
\qquad
k_3=k_2+q_y',
\qquad
q_y=q_y'.
\end{equation}
After shifting the remaining integration variables and using the
definition of the Landau-level form factors, the spatial integrations
factorize, yielding
\begin{equation}
\begin{split}
\mathcal{P}^{RA}_1(\bq,\bq',\Omega)
={}&
(2\pi)^2\delta^{(2)}(\bq-\bq') \frac{V_0^2}{(2\pi\ell_B^2)^2}
\int_\omega
\sum_{n_1,\ldots,n_4}
g^R_{n_1}(\omega+\Omega)
g^R_{n_2}(\omega+\Omega)
\\
&\times
g^A_{n_3}(\omega)
g^A_{n_4}(\omega)
|J_{n_1n_4}(\bq)|^2
|J_{n_2n_3}(\bq)|^2 ,
\end{split}
\label{eq:B4}
\end{equation}
where each pair of the electronic propagators contributes
a factor of $1/(2\pi\ell_B^2)$.

In the strong-field limit, we project onto the highest partially filled
Landau level, $n_1=n_2=n_3=n_4=N$.  
 Using the relation
$\Gamma^2=V_0^2/(2\pi\ell_B^2)$, the first-order $RA$ correction becomes
\begin{equation}
\mathcal{P}^{RA}_1(\bq,\bq',\Omega)
=
(2\pi)^2\delta^{(2)}(\bq-\bq')
\frac{1}{{ 2\pi}\ell_B^2}
\int_\omega
|J_N(\bq)|^4
\Gamma^2
\left[g_N^R(\omega+\Omega)\right]^2
\left[g_N^A(\omega)\right]^2 .
\label{eq:PRA_appendix}
\end{equation}

Using the momentum-space convention introduced above, the diagonal
$RA$ and $RR$ contributions are therefore
\begin{align}
\mathcal{P}^{RA}_1(\bq,\Omega)
&=
\frac{1}{2\pi\ell_B^2}
\int_\omega
\Gamma^2 |J_N(\bq)|^4
\left[g_N^R(\omega+\Omega)\right]^2
\left[g_N^A(\omega)\right]^2 ,
\label{eq:PRA1_diag}
\\
\mathcal{P}^{RR}_1(\bq,\Omega)
&=
\frac{1}{2\pi\ell_B^2}
\int_\omega
\Gamma^2 |J_N(\bq)|^4
\left[g_N^R(\omega+\Omega)\right]^2
\left[g_N^R(\omega)\right]^2 .
\label{eq:PRR1_diag}
\end{align}

The procedure can be generalized to higher orders and yields
\begin{align}
\mathcal{P}^{RA}_n(\bq,\Omega)
&=
\frac{1}{2\pi\ell_B^2}
\int_\omega
\Gamma^{2n} |J_N(\bq)|^{2+2n}
\left[g_N^R(\omega+\Omega)\right]^{n+1}
\left[g_N^A(\omega)\right]^{n+1} ,
\label{eq:PRAn_diag}
\\
\mathcal{P}^{RR}_n(\bq,\Omega)
&=
\frac{1}{2\pi\ell_B^2}
\int_\omega
\Gamma^{2n} |J_N(\bq)|^{2+2n}
\left[g_N^R(\omega+\Omega)\right]^{n+1}
\left[g_N^R(\omega)\right]^{n+1} .
\end{align}

\section{Particle-number conservation and the long-wavelength limit}
\label{app:longwavelength}

In this appendix, we examine the long-wavelength behavior of the
polarization function in the strong-field regime. We first verify that
the ladder-resummed response satisfies particle-number conservation,
$\mathcal{P}(\bq=0,\Omega)=0$ for finite $\Omega$. We then expand
around $q=0$ to obtain the leading diffusive response for
$qR_c\ll1$ and $\Omega\ll\Gamma$.

\subsection{Particle-number conservation at $q=0$}
\label{app:number}

A useful consistency check on the ladder-resummed polarization function
is particle-number conservation, which requires
\begin{equation}
\mathcal{P}(\bq=0,\Omega)=0,
\qquad
\Omega\neq0.
\label{eq:number_conservation}
\end{equation}
At zero momentum, the diagonal Landau-level form factor satisfies
$J_N(0)=1$. The ladder-resummed polarization, Eq.~\eqref{Pi}, therefore
takes the form
\begin{equation}
\mathcal{P}(0,\Omega)
=\frac{1}{2\pi\ell_B^2}
\int_\omega
\left[
\frac{
g_N^R(\omega+\Omega)g_N^A(\omega)
}{
1-\Gamma^2
g_N^R(\omega+\Omega)g_N^A(\omega)
}
-
\frac{
g_N^R(\omega+\Omega)g_N^R(\omega)
}{
1-\Gamma^2
g_N^R(\omega+\Omega)g_N^R(\omega)
}
\right].
\label{eq:C1}
\end{equation}

The cancellation follows directly from the SCBA equation for the
Green's function,
\begin{equation}
\left[g_N^{R/A}(\omega)\right]^{-1}
=
\omega-E_N+E_F
-\Gamma^2 g_N^{R/A}(\omega).
\label{eq:SCBAidentity}
\end{equation}
We apply Eq.~\eqref{eq:SCBAidentity} to the Green's functions at
$\omega+\Omega$ and $\omega$. Subtracting the two equations and
multiplying by
$g_N^R(\omega+\Omega)g_N^\alpha(\omega)$, with $\alpha=A,R$, gives
\begin{equation}
\left[
g_N^\alpha(\omega)-g_N^R(\omega+\Omega)
\right]
\left[
1-\Gamma^2
g_N^R(\omega+\Omega)g_N^\alpha(\omega)
\right]
=
\Omega\,
g_N^R(\omega+\Omega)g_N^\alpha(\omega).
\end{equation}
We therefore obtain the identity
\begin{equation}
\frac{
g_N^R(\omega+\Omega)g_N^\alpha(\omega)
}{
1-\Gamma^2
g_N^R(\omega+\Omega)g_N^\alpha(\omega)
}
=
\frac{
g_N^\alpha(\omega)-g_N^R(\omega+\Omega)
}{\Omega},
\qquad
\alpha=A,R.
\label{eq:WardSCBA}
\end{equation}

Substituting Eq.~\eqref{eq:WardSCBA} into Eq.~\eqref{eq:C1}, the
difference between the $RA$ and $RR$ contributions reduces to
\begin{equation}
\frac{
g_N^A(\omega)-g_N^R(\omega)
}{\Omega}
=
-\frac{2i}{\Omega}\,
\operatorname{Im}g_N^R(\omega),
\end{equation}
which is purely imaginary. Since the definition of $\int_\omega$ in
Eq.~\eqref{eq:A0} includes taking the real part, this contribution
vanishes, and hence
\begin{equation}
\mathcal{P}(\bq=0,\Omega)=0,
\qquad \Omega\neq0.
\end{equation}
Thus, the ladder-resummed polarization explicitly satisfies
particle-number conservation.

\subsection{Long-wavelength limit and the diffusion pole}
\label{app:diff}

We now consider small but finite momentum. The exact cancellation at
$q=0$ established above is lifted by the momentum dependence of the
Landau-level form factor. In the diffusive regime,
\begin{equation}
qR_c\ll1,
\qquad
\Omega\ll\Gamma,
\end{equation}
we expand the polarization to leading order in $q^2$ and $\Omega$.
For simplicity, we place the chemical potential at the center of the
highest partially filled Landau level, $E_F=E_N$.

It is convenient to introduce the dimensionless Green's functions
\begin{equation}
\gamma^{R,A}
=
\Gamma g_N^{R,A}(\omega),
\qquad
\bar{\gamma}^{R,A}
=
\Gamma g_N^{R,A}(\omega+\Omega).
\end{equation}
For frequencies within the disorder-broadened Landau level,
\begin{equation}
\gamma^R\gamma^A
=
\bar{\gamma}^R\bar{\gamma}^A
=
1.
\end{equation}

The singular contribution arises from the $RA$ ladder. At
$q=\Omega=0$, its denominator vanishes because
\begin{equation}
J_N(0)=1,
\qquad
\gamma^R\gamma^A=1.
\end{equation}
For $qR_c\ll1$ and $\omega,\Omega\ll\Gamma$, the leading corrections
are
\begin{equation}
|J_N(\bq)|^2
=
1-\frac{q^2R_c^2}{2},
\quad
\bar{\gamma}^R\gamma^A
=
1+\frac{i\Omega}{2\Gamma}.
\label{eq:smallqOmega}
\end{equation}
The $RA$ ladder denominator therefore becomes
\begin{equation}
1-|J_N(\bq)|^2\bar{\gamma}^R\gamma^A
=
\frac{q^2R_c^2}{2}
-\frac{i\Omega}{2\Gamma}
=
\frac{D_Nq^2-i\Omega}{2\Gamma},
\label{eq:diffusion_pole}
\end{equation}
where
\begin{equation}
D_N=R_c^2\Gamma
\label{eq:DN}
\end{equation}
is the diffusion coefficient within the highest partially filled
Landau level. 

By contrast, the $RR$ ladder does not develop a diffusion pole. At
the center of the Landau level,
$\gamma^R=\bar{\gamma}^R=-i$, and hence
$\bar{\gamma}^R\gamma^R=-1$. Since
$|J_N(\bq)|^2=1$ in the long-wavelength limit, the corresponding
denominators in Eq.~\eqref{Pi} remain finite,
\begin{equation}
1-|J_N(\bq)|^2\bar{\gamma}^R\gamma^R
=
2.
\end{equation}
Thus, the diffusion pole arises entirely from the $RA$ channel.

We can now use these results in the compact expression for the full
polarization, Eq.~\eqref{Pigamma}. There, the $RA$ and $RR$ ladder
factors are combined in $\mathcal{A}(q)$, defined in
Eq.~\eqref{eq:A}. Expanding $\mathcal{A}(q)$ in the same
long-wavelength, low-frequency limit gives
\begin{equation}
\operatorname{Im}\mathcal{A}(q)
=
-\frac{D_Nq^2}
{(D_Nq^2)^2+\Omega^2}.
\label{eq:ImAdiff}
\end{equation}
At the center of the Landau level,
\begin{equation}
g^A-g^R=\frac{2i}{\Gamma},
\end{equation}
and $\mathcal{J}_0^2(qR_c)=1$ in the long-wavelength limit.
It follows that only the
imaginary part of $\mathcal{A}(q)$ contributes to the real part
appearing in Eq.~\eqref{Pigamma}:
\begin{align}
\Re\left[
\mathcal{A}(q)\mathcal{J}_0^2(qR_c)
\left(g^A-g^R\right)
\right]
&=
-\frac{2}{\Gamma}\operatorname{Im}\mathcal{A}(q)
=
\frac{2}{\Gamma}
\frac{D_Nq^2}
{(D_Nq^2)^2+\Omega^2}.
\end{align}
Substituting this result into Eq.~\eqref{Pigamma}, we finally obtain
\begin{equation}
\mathcal{P}(\bq,\Omega)
=
\frac{\Omega}{2\pi^2\ell_B^2\Gamma}
\frac{D_Nq^2}
{(D_Nq^2)^2+\Omega^2}.
\label{eq:Pdiff_appendix}
\end{equation}
For any finite $\Omega$, this expression vanishes as $q^2$ for
$q\rightarrow0$, consistently recovering the particle-number
conservation condition $\mathcal{P}(\bq=0,\Omega)=0$.

\section{
Electrons as a thermal bath: conditions for validity
}\label{app:heat bath}
In this appendix, we establish the conditions under which
the electronic subsystem can be treated as a thermal bath.
With both electrons and phonons out of equilibrium, the system
is described by two coupled Boltzmann equations for the
non-equilibrium parts of the electron and phonon distribution
functions, $\delta f_\alpha$ and $\delta n_\bq$, respectively.
We choose the conventional parameterization
\bea
\delta f_\alpha
&=&n_{{\rm F},\alpha}
\left(1-n_{{\rm F},\alpha}\right)\eta_\alpha,
\quad
\delta n_\bq
=n_{{\rm B},\bq}
\left(1+n_{{\rm B},\bq}\right)\upsilon_\bq.
\eea
Here, $\alpha$ labels the electronic single-particle states
in the presence of the magnetic field, while $\bq$ denotes
the phonon momentum.
The quantities $n_{{\rm F},\alpha}$ and $n_{{\rm B},\bq}$
are the equilibrium Fermi and Bose distribution functions,
respectively.
The dimensionless functions $\eta_\alpha$ and $\upsilon_\bq$
characterize the corresponding deviations from local thermal
equilibrium, with the equilibrium statistical factors
explicitly separated out.

With this parameterization, the linearized phonon--electron
collision integral contains the following combination~\cite{physkin}:
\bea
\upsilon_\bq+\eta_{\alpha'}-\eta_\alpha.
\eea
Therefore, the deviation of the electronic subsystem from equilibrium can be neglected if
\bea
|\eta_{\alpha'}-\eta_\alpha|
\ll|\upsilon_\bq|.\label{condition1}
\eea
In the presence of a temperature gradient, 
\bea
|\eta_\alpha|
\sim l_{\rm el}\frac{|\nabla T|}{T},
\quad
|\upsilon_\bq|
\sim l_{\rm ph}(\bq)\frac{|\nabla T|}{T},
\eea
where $l_{\rm el}$ and $l_{\rm ph}(\bq)$  are the mean free paths of electrons and phonons, respectively. Thus, a sufficient condition for Eq.~\eqref{condition1}
to hold is 
\bea
 {l_{\rm ph}(\bq)\gg l_{\rm el}}.
\label{condition2}
\eea

When the Fermi energy lies within the disorder-broadened Landau level with width $\Gamma$, electrons diffuse with the coefficient given by Eq.~\eqref{eqDx}, which reaches its maximum value of $D_N=R_c^2\Gamma$ at half-filling $(x=0)$. 
We can thus identify the upper bound on the electronic mean
free path as
\bea
l_{\rm el} \sim R_c.
\eea
On the other hand,
\bea
l_{\rm ph}(\bq)\sim\frac{v_s}{\gamma_{\rm tot}(\bq)},
\eea
where $\gamma_{\rm tot}(\bq)$ is the total phonon scattering
rate defined in  a particular regime.

At the lowest temperatures, phonons are scattered predominantly by the boundaries, hence $l_{\rm ph}\sim L$ and the condition \eqref{condition2} reduces to $R_c\ll L$. For $n=10^{12}\,{\rm cm}^{-2}$, $B=2-10$\,T, and $L=5-10$\,$\mu{\rm m}$, the ratio $R_c/L
\sim 10^{-3}-10^{-2}$, and thus the condition \eqref{condition2} is satisfied with a large margin.

As temperature increases, the mean free path
$l_{\rm ph}(\bq)$ of thermally relevant phonons decreases,
while $l_{\rm el}$ remains nearly unchanged.
Nevertheless, the condition \eqref{condition2} is still satisfied for the example of BBG considered in Sec.~\ref{sec:bernal}.  
To illustrate this, 
we consider two regimes: the highest temperature range 
within the diffusive regime, described in Sec.~\ref{subsubsec:dif},  and the ballistic regime, described  in Sec.~\ref{subsubsec:multiple}.

In the high-temperature range of the diffusive regime, $\kappa_{\rm ph}\propto T^2$, as shown in Fig.~\ref{fig:5}. The corresponding phonon-electron scattering rate, $\gamma_{\rm ph-el}$, given by Eq.~\eqref{eq:T^2 high T}  is independent of $q$. In this range, the phonon-electron scattering dominates 
 {over} phonon-boundary one, and hence
\bea
l_{\rm ph}=v_s/\gamma_{\rm ph-el}=v_s d^2/\gamma_{\rm eff},
\eea
where $\gamma_{\rm eff}$ and $d$ are given by Eq.~\eqref{eq:gammae_d}. 
With the 
material parameters for BBG from Sec.~\ref{sec:bernal} we obtain 
\begin{equation}
\frac{l_{\rm ph}}{l_{\rm el}}\approx2544.26/B[{\rm T}],
\end{equation}
 {and thus the condition \eqref{condition2} is also satisfied with a large margin.}

In the ballistic limit, comparing Eq.~\eqref{eq:thermalfull} and Eq.~\eqref{eq:kappa_manyzeros_integral} we have 
\begin{equation}
    1/\gamma_{\rm tot}(u) = \frac{1}{\pi}\sqrt{\frac{a}{2\pi \gamma_0\gamma(u)}}.
\end{equation}
 We estimate this relaxation time at the characteristic
thermal phonon momentum $q_T\sim T/v_s$, corresponding
to $u=O(1)$.
  From Eq.~\eqref{eq:Pstar_manyzeros}, it follows that
$\gamma_{\rm eff}\propto B$ and $\Gamma^2\propto B$,
so that $\gamma(u)\propto T^2$ at fixed $u$ and is
independent of $B$.
Using $a\propto T/B$, we obtain
$\frac{1}{\gamma_{\rm tot}^{\rm eff}(q_T)}
\propto\frac{1}{\sqrt{BT}}$.
Setting $l_{\rm el}=R_c$ and
$l_{\rm ph}(q_T)=v_s/\gamma_{\rm tot}^{\rm eff}(q_T)$,
and using the material parameters for BBG, including
the fourfold spin-valley degeneracy, we obtain
\bea
\frac{l_{\rm ph}(q_T)}{l_{\rm el}}
\approx(24\text{--}34)
\sqrt{\frac{B[{\rm T}]}{T[{\rm K}]}},
\eea
where the numerical prefactor corresponds to sample
widths ranging from $5$ to $10\,\mu{\rm m}$.

In both regimes, the phonon mean free path substantially
exceeds the electronic mean free path for the material
parameters considered here, justifying the treatment
of the electronic subsystem as a thermal bath.
This condition is expected to be even better satisfied
at lower temperatures.

\end{widetext}

\bibliography{biblio}

\end{document}